\documentclass[twocolumn, resetfootnote]{aastex701}

\usepackage[utf8]{inputenc}
\usepackage{hyperref}
\usepackage{amsmath}
\usepackage{graphicx}
\usepackage{xcolor}
\usepackage{float}
\usepackage{color,soul}
\usepackage{bm}
\usepackage{wasysym}
\usepackage{upgreek}
\usepackage{natbib}
\usepackage{makecell}
\usepackage{enumitem}
\usepackage{multirow}
\usepackage{xspace}
\usepackage{todonotes}

\newcommand\PaG{Pa$\gamma$\xspace}
\newcommand\PaB{Pa$\beta$\xspace}
\newcommand\BrG{Br$\gamma$\xspace}

\newcommand\Lacc{\ensuremath{L_{\mathrm{acc}}}\xspace}

\defcitealias{Betti2023}{B23}

\shorttitle{Accretion in Young Brown Dwarfs}
\shortauthors{Betti et al.}

\begin{document}

\title{Accretion Properties of Young Brown Dwarfs: Correlation between Near-Infrared Line Luminosity and Accretion Luminosity}

\author[0000-0002-8667-6428]{S. K. Betti}
\affiliation{Department of Astronomy, University of Massachusetts, Amherst, MA 01003, USA}
\affiliation{Space Telescope Science Institute, Baltimore, MD, 21218, USA}
\email[show]{sbetti@stsci.edu}

\author[0000-0002-7821-0695]{K. B. Follette}
\affiliation{Department of Physics and Astronomy, Amherst College, Amherst, MA 01003, USA}
\email{kfollette@amherst.edu}

\author[0000-0002-4479-8291]{K. Ward-Duong}
\affiliation{Department of Astronomy, Smith College, Northampton, MA, 01063, USA}
\email{kwardduong@smith.edu}

\author[0000-0002-2919-7500]{G.-D. Marleau}
\affiliation{Fakult\"at f\"ur Physik,
Universit\"at Duisburg--Essen,
Lotharstra\ss{}e 1,
47057 Duisburg, Germany
}
\affiliation{Max-Planck-Institut f\"ur Astronomie,
K\"onigstuhl 17,
69117 Heidelberg, Germany
}
\affiliation{Division of Space Research and Planetary Sciences,
Physics Institute, University of Bern,
Gesellschaftsstr.~6,
3012 Bern, Switzerland}
\email{gabriel.marleau@uni-due.de}

\author[0000-0003-0568-9225]{Y. Aoyama}
\affiliation{School of Physics and Astronomy, Sun Yat-sen University, Guangdong 519082, People's Republic of China}
\email{yaoyama@pku.edu.cn}

\author{J. Bary}
\affiliation{Department of Physics and Astronomy, Colgate University, Hamilton, NY, 13346, USA}
\email{jbary@colgate.edu}

\author{J. Louison}
\affiliation{Department of Astronomy, University of Massachusetts, Amherst, MA 01003, USA}
\email{jlouison@umass.edu}

\author[0000-0003-1639-510X]{C. Robinson}
\affiliation{Division of Physics and Astronomy, Alfred University, 1 Saxon Drive, Alfred, NY 14802, USA}
\email{robinsonc@alfred.edu}


\begin{abstract}
For young brown dwarfs (BD, $0.0125<M_*/M_\odot<0.075$), accurately measuring accretion rates is crucial for understanding substellar formation. Direct measurements from UV excess are limited due to telescope sensitivity of these faint objects. Instead, empirical stellar relationships that relate hydrogen line emission to accretion luminosity have been extrapolated down to the planetary mass regime. It is unclear if these relationships hold for BDs, as substellar theory and observations call into question the validity of these relationships at substellar masses.   
We present Southern Astrophysical Research and Apache Point Observatory TripleSpec near-infrared spectra (0.8--2.5~$\upmu$m) of 32 accreting BDs. We report Pa$\beta$ ($N=15$), Pa$\gamma$ ($N=20$), and Br$\gamma$ ($N=2$) line fluxes. Together with $L_\mathrm{acc}$ derived from literature Balmer continuum excess measurements, we obtain BD  Pa$\beta$ and Pa$\gamma$ $L_\mathrm{line}$--$L_\mathrm{acc}$ scaling relationships. We find substellar scaling relationships require a $\sim~0.7$~dex lower $L_\mathrm{acc}$ for a given $L_\mathrm{line}$ compared to stellar relationships, and removes the offset between continuum- and NIR-derived accretion rates found using stellar relationships. These results suggest separate substellar scaling relationships are needed to derive accurate BD accretion rates.  
We compare the line ratios to models of the shock or accretion flow to determine the source of the emission, as observations and models of planetary mass companions have found their line emission could originate from the shock region.  We measure low free-fall velocities, $v_0\sim50-300$~km/s, which is expected for shocked emission. However, we find that neither mechanism dominates and a mixture of shock and magnetospheric accretion flow emission contribute to line emission for BD accretion.
\end{abstract}



\section{Introduction} \label{sec:intro}

Brown dwarfs (BDs) have been detected as isolated objects, binaries, and bound companions orbiting higher-mass stars \citep[e.g.\ SR12 c, CT Cha B, DH Tau B, TWA 27 B, 2MASS J11151597+1937266;][]{Santamaria-Miranda2018,Santamaria-Miranda2019, Wu2015, Zhou2014, Luhman2023, Viswanath2024}, painting a complicated picture for the mechanisms that control their formation.  Gravitational core collapse from a small molecular cloud core has been the dominant proposed formation mechanism to explain the presence of young isolated brown dwarfs \citep{Bate2005, BateBonnell2005}, wherein they form similarly to stars, but on a smaller scale \citep{Jayawardhana2002}.  As the cloud core collapses, a circumstellar disk is formed, from which the BD can accrete and grow \citep{Hartmann2016}.  It has been assumed that if these objects are the lowest mass end of the stellar initial mass function (IMF) and form similarly to higher mass Classical T Tauri stars (CTTS), they should likewise follow the same $\dot M\propto M_*^{2}$ relationship between accretion rate $\dot M$ and stellar mass $M_*$ seen in the stellar regime \citep{Muzerolle2005, Mohanty2005, Natta2006, Hartmann2016}.

Accretion rate determinations for young stars are based on the magnetospheric accretion paradigm,
in which gas free-falls onto the stellar photosphere along magnetic field lines \citep{Hartmann2016}. Observational estimates of
$\dot M$ are derived either from ultraviolet (UV) continuum emission excess caused by the release of energy at the accretion shock \citep[e.g.][]{Gullbring1998, Calvet1998, Rigliaco2012, Alcala2014, Alcala2017, Manara2016, Fiorellino2025} or from pre-shock hydrogen line emission emitted in the accretion stream \citep[e.g][]{Natta2006, Gatti2006, Gatti2008, Manara2021}.  For BDs, measuring continuum excess is extremely difficult, as the low accretion rates require high sensitivity instruments and long integration times \citep{Herczeg2008, Herczeg2009}.  

Therefore, for the lowest-mass accretors, accretion rates are more commonly estimated from emission lines, where line luminosities have been related to UV continuum luminosity through a range of empirical scaling relations \citep{Natta2004, Rigliaco2012, Alcala2014, Alcala2017, Fiorellino2025}.  These relations have been derived and tested for young stars, and have been assumed to hold for both brown dwarfs and planets \citep{Natta2004, Murphy2018, Santamaria-Miranda2018}.  However, as shown in \citet[][hereafter \citetalias{Betti2023}]{Betti2023}, systematic differences between accretion rates derived from continuum excess and line luminosity, especially from infrared lines, begin to appear in the substellar regime, potentially highlighting differences in scaling relations and therefore accretion properties. Recent works (\citetalias{Betti2023}, \citealp{Almendros-Abad2024}), have found that, for BDs, accretion rates appear to decrease with decreasing mass and increasing age, while for stars, the relation appears to flatten, implying potential evolutionary differences in how objects at different masses accrete material. Observations of BDs find that the lifetime of circumstellar disks around BDs is longer than for CTTS \citep{Carpenter2006, Dahm2007, Scholz2007, Mamajek2009}; theoretical models have assumed significant differences in the accretion processes for planets compared to stars \citep[e.g.,][]{Miki1982,Tanigawa2012} and have computed the resulting planetary shock emission with non-equilibrium  models \citep{Aoyama2021}. All together, these differences between stars, BDs, and planets have raised questions of how common magnetospheric accretion is as the main growth mechanism for substellar objects and at which masses.

In this work, we present new NIR Pa$\beta$ and Pa$\gamma$ substellar scaling relations derived from known accreting BDs.  These BDs have been selected from the Comprehensive Archive of Substellar and Planetary Accretion Rates \citepalias[CASPAR;][]{Betti2023}, a database of accretion rates and physical properties of $\sim1000$ accreting stars, brown dwarfs, and planets. The properties of the CASPAR objects have been systematically rederived from a compilation of literature sources in order to investigate statistically the scatter and variability in the stellar and brown dwarf populations.   
Using simultaneous 1--2.5~$\upmu$m NIR spectroscopy of our sample, we extract hydrogen line fluxes and empirically relate them to accretion luminosities in order to derive accretion rates, aiming to understand the physical mechanisms and accretion processes that govern brown dwarfs compared to stars.  In a companion paper \citep{Louison2025}, we will explore these relationships for optical Balmer emission lines as well.      

In Section~\ref{sec:soar_sample}, we present our new Southern Astrophysical Research (SOAR) and 
Apache Point Observatory (APO) TripleSpec observations and discuss our data reduction procedure.  In Section~\ref{sec:soar_specfitting}, we discuss spectral and photospheric fitting used to derive physical properties, while in Section~\ref{sec:balmer}, we discuss how the Balmer excess continuum derived $L_\mathrm{acc}$ values are gathered. In Section~\ref{sec:soar_emission}, we measure the line fluxes for each hydrogen emission lines in our spectra. In Section~\ref{sec:soar_accretion}, we present new accretion luminosity ($L_\mathrm{acc}$) to line luminosity ($L_\mathrm{line}$) scaling relationships for brown dwarfs and the measured accretion rates for our sample. We compare our results to the accretion rates, statistical trends, and $\dot M$--$M_*$ relationships given in CASPAR \citepalias{Betti2023}. In Section~\ref{sec:lineratios}, we discuss what our observations reveal about emission line geometry in BDs.  We then conclude in Section~\ref{sec:soar_conclusion} by summarizing the main results.  


\section{Sample, Observations, and Reductions} \label{sec:soar_sample}

\begin{figure}[t!]
    \centering
    \includegraphics[width=\linewidth]{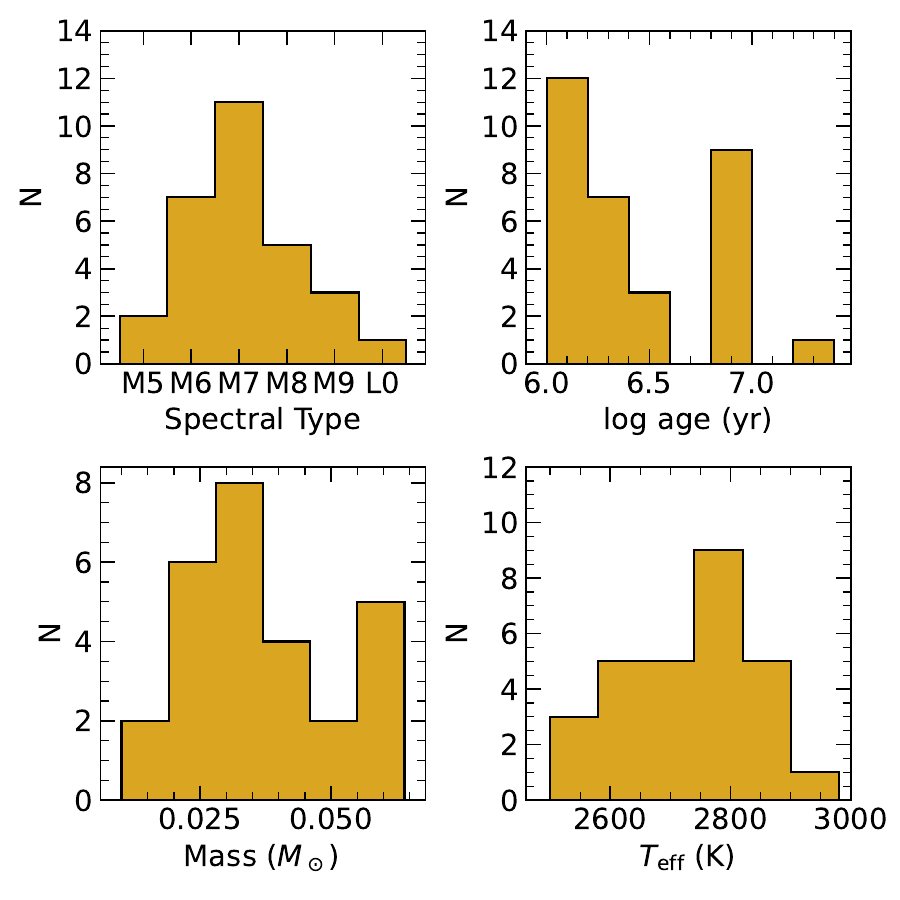}
    \caption{Physical properties of the sample for spectral type (upper left), age (upper right), mass (lower left), and effective temperature (lower right) for the 32 objects in our sample.}
    \label{fig:soar_phyparams}
\end{figure}

We select 32 known BD accretors across the entire BD mass regime in CASPAR \citepalias[$0.0125 < M_*/M_\odot < 0.075$;][]{Betti2023}.  We show the distributions of properties for our sample in Fig.~\ref{fig:soar_phyparams}. As one of the goals of this work is to derive empirically NIR accretion luminosity scaling relationships, our sample of accreting brown dwarfs contains all known BDs with measured UV continuum excess measurements ($N=24$; as of Fall 2025). Additionally, as a second goal, we included a set ($N=8$) of brown dwarfs without prior continuum excess measurements and no Pa$\beta$, Pa$\gamma$, or Br$\gamma$ detections to fill in the mass parameter space and provide a larger sample for comparison.  In total, our sample is composed of BDs from multiple star forming regions, including Taurus ($2\pm1$~Myr; \citealp{Krolikowski2021}, with some objects from the L1524 (1.6~Myr), L1527 (2.6~Myr), L1546 (2~Myr), L1551 (1.7~Myr) sub-regions), Chamaeleon~I ($1.5\pm0.5$~Myr; \citealp{Galli2021}), Upper Scorpius ($10\pm3$~Myr; \citealp{Luhman2020}), Lupus ($2.6\pm0.5$~Myr; \citealp{Luhman2020}), and $\rho$ Ophiuchus ($2\pm1.2$~Myr; \citealp{Esplin2020}). 

\citetalias{Betti2023} found that multi-epoch variability was moderate ($<0.9$ dex, compared to $\sim2$ dex in $\dot M$ seen at a given mass) in the CASPAR sample.  Therefore, we use the accretion luminosities derived from the UV excess continuum measurements in order to determine NIR scaling relationships. All but one of our objects are isolated brown dwarfs; we additionally include SR12 c, a known BD companion located 8\farcs7 from the host binary SR 12 (AB) \citep{Kuzuhara2011}. Previous NIR work studying the accretion of SR12 c found it accretes similarly to isolated BDs \citep{Santamaria-Miranda2018, Santamaria-Miranda2019}.  

All objects in this sample were observed with either the TripleSpec 4.1 Near-IR spectrograph \citep{Schlawin2014} on the SOAR Telescope ($N=24$) or its twin TripleSpec Near-IR spectrograph \citep{Wilson2004} on the Astrophysical Research Consortium (ARC) 3.5 m at Apache Point Observatory (APO; $N=8$).
The data in the sample were taken over the course of seven semesters (2020A--2024A) with five runs at SOAR (PI S.~Betti) and four runs at APO (PI J.~Bary and PI S.~Betti).  (Nine objects are observed in more than one epoch, giving 42 observations.)

The twin TripleSpec instruments cover 0.80--2.47~$\upmu$m with a fixed 1\farcs1 $\times$ 28\arcsec\ slit at moderate resolution ($R\sim3500$).  Observations were taken with the slit aligned to the parallactic angle, except for SR12 c, where the slit was aligned perpendicularly to the position angle of the companion in order to minimize host PSF contamination.  All observations were taken in an ABBA nod cycle. A summary of the observations is given in Table~\ref{tab:observinglog}.  Spectra were reduced using SpeXtool \citep{Cushing2004} following the same procedure as in \citet{Betti2022b}. First, we subtract A and B frames for sky removal, identify the orders, extract the spectra, and wavelength calibrate from arc lamps.  Using a spectrophotometric standard observed either before or after each object, we then correct for telluric contamination and flux calibrate.  This is performed using the SpeXtool \texttt{xtellcor} software from \citet{Vacca2003}.  Finally, we median combine all exposures for each object to produce a final spectrum and merge the orders\footnote{Our data is available at \url{https://doi.org/10.5281/zenodo.20349961}.}.

\begin{deluxetable*}{ll|lccccc}						
\tablecaption{Observing Log							
\label{tab:observinglog}}							
\tablewidth{0pt}	
\tabletypesize{\footnotesize}
\tablehead{\colhead{Object} & \colhead{Star Forming} & \colhead{RA (J2000)} & \colhead{Dec. (J2000)} & \colhead{Date} & \colhead{Telescope} & \colhead{N$\times t_\mathrm{exp}$} & \colhead{$t_\mathrm{tot}$} \\
\colhead{} & \colhead{Region} & \colhead{h:m:s} & \colhead{$^\circ$ '  ''} & \colhead{} & \colhead{} & \colhead{(s)} & \colhead{(s)}}	
\startdata
ISO-Oph 102	&	$\rho$ Oph  &	16:27:06.59	&	$-$24:41:48.88	&	2020-06-29	&	APO	&	12	$\times$	180	&	2160	\\
USCo CTIO 113	&	Upper Scorpius	&	15:56:01.04 	&	$-$23:38:08.14	&	2020-06-29	&	APO	&	16	$\times$	180	&	2880	\\
ISO-Oph 032	&	$\rho$ Oph	&	16:26:21.90	&	$-$24:44:39.72	&	2020-06-30	&	APO	&	8	$\times$	180	&	1440	\\
KPNO Tau 4	&	Taurus (L1524)	&	04:27:27.99 	&	$+$26:12:05.08	&	2021-02-05	&	APO	&	16	$\times$	180	&	2880	\\
2MASS J11070324-7610565	&	Chamaeleon I	&	11:07:03.24	&	$-$76:10:56.66	&	2021-05-24	&	SOAR	&	40	$\times$	60	&	2400	\\
Cha H$\alpha$ 1	&	Chamaeleon I	&	11:07:16.67	&	$-$77:35:53.20	&	2021-05-25	&	SOAR	&	28	$\times$	60	&	1680	\\
ISO-Oph 032	&	$\rho$ Oph	&	16:26:21.90	&	$-$24:44:39.72	&	2021-05-25	&	SOAR	&	12	$\times$	60	&	720	\\
ISO-Oph 102	&	$\rho$ Oph 	&	16:27:06.59	&	$-$24:41:48.88	&	2021-05-25	&	SOAR	&	16	$\times$	60	&	960	\\
Oph J162225-240515A	&	Upper Scorpius	&	16:22:25.20	&	$-$24:05:13.63	&	2021-05-25	&	SOAR	&	16	$\times$	180	&	2880	\\
SR12 c	&	$\rho$ Oph &	16:27:19.66	&	$-$24:41:48.82	&	2021-05-25	&	SOAR	&	44	$\times$	180	&	7920	\\
2MASS J04390396+2544264	&	Taurus (L1546)	&	04:39:03.96	&	$+$25:44:26.33	&	2021-10-25	&	SOAR	&	56	$\times$	60	&	3360	\\
CFHT-BD-Tau 4	&	Taurus (L1527)	&	04:39:47.48	&	$+$26:01:40.69	&	2021-10-25	&	SOAR	&	32	$\times$	30	&	960	\\
Cha H$\alpha$ 2	&	Chamaeleon I	&	11:07:42.34	&	$-$77:33:59.38	&	2021-10-25	&	SOAR	&	32	$\times$	30	&	960	\\
KPNO Tau 4	&	Taurus (L1524)	&	04:27:27.99	&	$+$26:12:05.08	&	2021-10-30	&	APO	&	16	$\times$	180	&	2880	\\
KPNO Tau 7	&	Taurus (L1524)	&	04:30:57.20	&	$+$25:56:39.54	&	2021-10-30	&	APO	&	16	$\times$	180	&	2880	\\
KPNO Tau 6	&	Taurus (L1524)	&	04:30:07.24	&	$+$26:08:20.70	&	2021-10-31	&	APO	&	16	$\times$	180	&	2880	\\
2MASS J04390396+2544264	&	Taurus (L1546)	&	04:39:03.96	&	$+$25:44:26.33	&	2021-11-03	&	APO	&	16	$\times$	240	&	3840	\\
2MASS J11011926-7732383	&	Chamaeleon I	&	11:01:19.26	&	$-$77:32:38.31	&	2022-01-23	&	SOAR	&	102	$\times$	60	&	6120	\\
Cha H$\alpha$ 2	&	Chamaeleon I	&	11:07:42.34	&	$-$77:33:59.38	&	2022-01-23	&	SOAR	&	68	$\times$	30	&	2040	\\
Cha H$\alpha$ 6	&	Chamaeleon I	&	11:08:39.50	&	$-$77:34:16.74	&	2022-01-23	&	SOAR	&	68	$\times$	30	&	2040	\\
Cha H$\alpha$ 3	&	Chamaeleon I	&	11:07:52.25	&	$-$77:36:57.04	&	2022-01-24	&	SOAR	&	76	$\times$	30	&	2280	\\
Cha H$\alpha$ 11	&	Chamaeleon I	&	11:08:29.25	&	$-$77:39:19.78	&	2022-01-24	&	SOAR	&	126	$\times$	60	&	7560	\\
Lup 706	&	Lupus	&	16:08:37.33	&	$-$39:23:10.92	&	2022-01-24	&	SOAR	&	19	$\times$	180	&	3420	\\
Cha H$\alpha$ 11	&	Chamaeleon I	&	11:08:29.25	&	$-$77:39:19.78	&	2022-02-18	&	APO	&	40	$\times$	180	&	7200	\\
2MASS J11013205-7718249	&	Chamaeleon I	&	11:01:32.04	&	$-$77:18:25.1	&	2022-03-19	&	SOAR	&	12	$\times$	180	&	2160	\\
2MASS J11020983-3430355	&	TW Hya	&	11:02:09.84	&	$-$34:30:35.6	&	2022-03-19	&	SOAR	&	24	$\times$	60	&	1440	\\
2MASS J15414081-3345188	&	Upper Centaurus Lupus	&	15:41:40.81	&	$-$33:45:18.8	&	2022-03-19	&	SOAR	&	33	$\times$	180	&	5940	\\
Cha H$\alpha$ 1	&	Chamaeleon I	&	11:07:16.67	&	$-$77:35:53.2	&	2022-03-19	&	SOAR	&	40	$\times$	60	&	2400	\\
Cha H$\alpha$ 7	&	Chamaeleon I	&	11:07:37.74	&	$-$77:35:30.8	&	2022-03-19	&	SOAR	&	48	$\times$	60	&	2880	\\
DENIS-P J160603.9-205644	&	Upper Scorpius	&	16:06:03.91	&	$-$20:56:44.44	&	2022-03-19	&	SOAR	&	16	$\times$	60	&	960	\\
2MASS J11013205-7718249	&	Chamaeleon I	&	11:01:32.04	&	$-$77:18:25.1	&	2022-03-20	&	SOAR	&	32	$\times$	180	&	5760	\\
Cha H$\alpha$ 1	&	Chamaeleon I	&	11:07:16.67	&	$-$77:35:53.2	&	2022-03-20	&	SOAR	&	36	$\times$	60	&	2160	\\
Cha H$\alpha$ 7	&	Chamaeleon I	&	11:07:37.74	&	$-$77:35:30.8	&	2022-03-20	&	SOAR	&	56	$\times$	60	&	3360	\\
2MASS J12073346-3932539	&	TW Hya	&	12:07:33.40	&	$-$39:32:54.0	&	2022-12-09	&	SOAR	&	47	$\times$	60	&	2820	\\
2MASS J04414825+2534304	&	Taurus (L1527)	&	04:41:48.20	&	$+$25:34:30	&	2022-12-10	&	SOAR	&	47	$\times$	60	&	2820	\\
MHO 5	&	Taurus (L1551)	&	04:32:16.07	&	$+$18:12:46.4	&	2022-12-10	&	SOAR	&	52	$\times$	30	&	1560	\\
KPNO Tau 12	&	Taurus	&	04:19:01.00	&	$+$28:02:48	&	2022-12-11	&	SOAR	&	60	$\times$	180	&	10800	\\
S Ori 36	&	$\sigma$ Ori	&	05:39:26.86	&	$-$02:36:56.2	&	2022-12-11	&	SOAR	&	10	$\times$	180	&	1800	\\
Oph J162225-240515B	&	Upper Scorpius	&	16:22:25.21 &  $-$24:05:15.56	&	2024-04-22 &	APO	&	44	$\times$	180 	&	7920	\\
UScoCTIO 128	&	Upper Scorpius	&	15:59:11.35 &  $-$23:38:00.35	&	2024-04-22 &	APO	&	16	$\times$	180 	&	2880	\\
UScoCTIO 112	&	Upper Scorpius	&	16:00:26.70 &  $-$20:56:31.61	&	2024-06-18 &	APO	&	60	$\times$	60 	&	3600	\\
2MASS J16072382-2211018	&	Upper Scorpius	&	16:07:23.82 & $-$22:11:01.87	&	2024-06-18 &	APO	&	44	$\times$	180 	&	7920	\\
\enddata	
\end{deluxetable*}


\section{Physical Properties of the Substellar Objects} \label{sec:soar_specfitting}

\subsection{Comparison to Atmospheric Models} \label{sec:model_fitting}
Although all of the objects in our sample have previously measured physical properties from the literature, we rederive the properties necessary for accretion estimation in a self-consistent manner. In order to derive BD photospheric properties for each spectrum, we use synthetic \texttt{BT-Settl CIFIST 2015} spectra \citep{Caffau2011, Allard2012} box-car smoothed to match the resolution of TripleSpec.  We select models with effective temperatures $T_\mathrm{eff}$=1600--3200~K ($\Delta T_\mathrm{eff}=100$~K) and surface gravities $\log g=3$--5~dex ($\Delta \log g=0.5$~dex).  We assume that our objects have solar abundances, based on previous metallicity measurements for young associations, including Chameleon~I \citep{James2006, Santos2008}. Finally, we adopt the reddening law of \citet{Cardelli1989} assuming $R_V=3.1$ and fit for the visual extinctions $A_V$. 

We use the \texttt{species} package \citep{Stolker2020} to find the best fit synthetic spectra from the \texttt{BT-Settl} atmospheric models; we provide our fitting code\footnote{\url{https://github.com/sbetti22/bdfit}} as published on Zenodo \citep{bdfit}. For the \texttt{species} atmospheric model fitting, we choose the Monte Carlo algorithm \texttt{UltraNest}\footnote{\url{https://johannesbuchner.github.io/UltraNest/}} \citep{Buchner2021} to sample our parameter space with 2000 live points. We fit for effective temperature, radius, $\log g$, and visual extinction over the JHK bands after masking out the telluric regions and hydrogen and helium emission lines. The radius is derived during the fitting using the distance from the Gaia Data Release 3 (DR3; \citealt{GAIADR32016,GAIADR32023, Bailer-Jones2021}). This method has been found to provide accurate results for low-mass objects \citep{Manjavacas2024}. 

The  MCMC fitting  uncertainties are found from the uncertainty on our spectral flux (and distance, though in practice this is negligible); they do not take into account the accuracy of the model grid temperatures and are likely underestimated. 
Therefore, to determine more conservative uncertainties, we follow the steps of \citetalias{Betti2023}, which are as follows. We first determine spectral type using the spectral type (SpT)--effective temperature ($T_\mathrm{eff}$) conversions of \citet{Herczeg2014}.  Using the best fit $T_\mathrm{eff}$s found from atmospheric fitting, we interpolate over the SpT--$T_\mathrm{eff}$ relationship to find a precise SpT.  We assume an uncertainty on the SpT following \citet{Herczeg2014}.  Then, using evolutionary models \citep{Baraffe2015} and literature ages (see Section~\ref{sec:massage}), we convert the SpT uncertainty back into a temperature uncertainty and propagate the errors for other parameters.  

Several ($N=16$) of these systems have known disks \citep{Close2007, Scholz2007,Rilinger2021,Testi2016, Wu2022, Scholz2006,Pascucci2016, Sanchis2020}, and even small excess disk emission could cause overestimation of the flux contribution at $K$-band. However, we first fit our objects assuming no disk contribution, and find 21 of our objects are fit satisfactorily by the synthetic spectra over the JHK bands\footnote{As a test, we additionally fit only the JH bands to these objects, which produced similar results.}.   

Eleven spectra (2MASS J11070324-7610565, 2MASS J15414081-3345188, Cha H$\alpha$ 6, ISO-Oph 032, ISO-Oph 102, KPNO Tau 7, KPNO Tau 12, Oph J162225-240515A, Oph J162225-240515B, SR12 c, UScoCTIO 112) showed poor fits in the $K$ band likely due to a circumstellar disk component. 
Of these 11 objects, nine have known disks identified previously via SED fitting \citep[2MASS J15414081-3345188, KPNO Tau 7, KPNO Tau 12, Oph J162225-240515A, Oph J162225-240515B, UScoCTIO 112;][]{Close2007, Scholz2007,Rilinger2021}, or ALMA submillimeter continuum detections \citep[ISO-Oph 032, ISO-Oph 102, SR12 c;][]{Testi2016, Wu2022, Wu2026}.  One object has only an ALMA upper limit \citep[Cha H$\alpha$ 6;][]{Pascucci2016} while 2MASS J11070324-7610565 does not have any previous evidence of a disk in the literature. The other six systems with known disks (2MASS J04390396+2544264, \citealp{WardDuong2018}; 2MASS J04414825+2534304, \citealp{WardDuong2018}; CFHT-BD-Tau 4, \citealp{Rilinger2021}; KPNO Tau 4, \citealp{Scholz2006}; KPNO Tau 6, \citealp{Rilinger2021}; Lup706, \citealp{Sanchis2020}) were well fit in the K-band with only an atmospheric model.

For the 11 spectra where initial atmosphere-only fits revealed potential disk emission, after determining an increase in the extinction or changing our priors did not produce a good fit, we added a simple blackbody component to our fits to account for thermal emission from a disk.  This blackbody component has two free parameters: the inner rim temperature and inner rim radius, which represent the temperature and radial location of the inner disk wall that is thermally irradiated by the brown dwarf and is the primary source of the NIR excess. We find that the disk + photosphere model reproduce the JHK spectral shape and excess $K$-band emission for all 12 spectra.  

We adopt the best fit JHK parameters or JHK+disk parameters for each object as listed in Table~\ref{tab:phyprop}, and show a representative sample for a range of temperatures in Fig.~\ref{fig:soar_fivespec}.
In Appendix~\ref{app:allmodfits}, we show the best photospheric model (either JHK or JHK+disk fit) for every spectrum.

\begin{figure*}[thp]
    \centering
    \includegraphics[width=\linewidth]{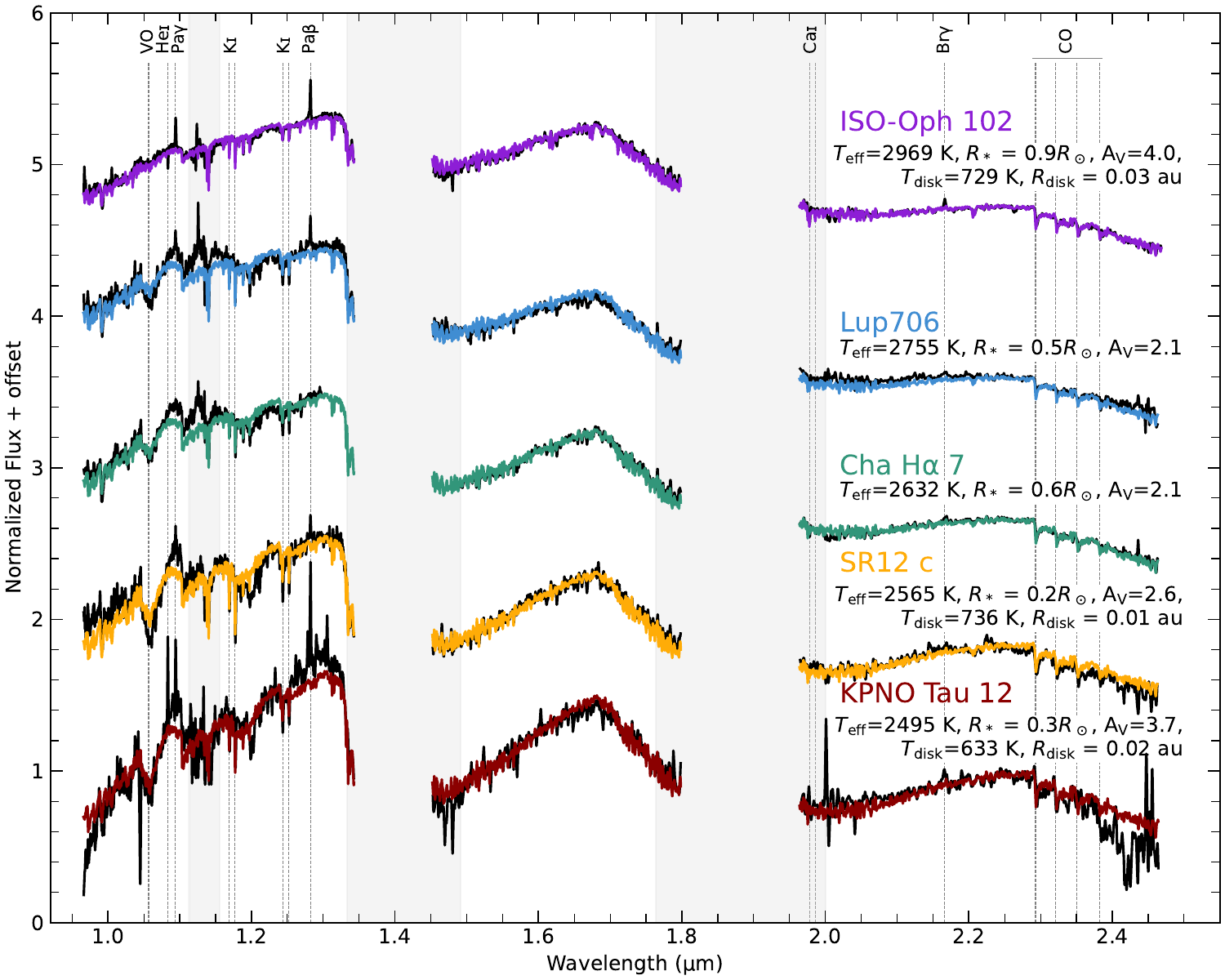}
    \caption{Example of \texttt{BT-SETTL CIFIST} model fitting with \texttt{species} (colored models) across the temperature range of our BD sample (black spectra). The gray bands indicate regions of high telluric absorption. The models reproduce the underlying pseudo-continuum to a high degree across the full NIR spectra. }
    \label{fig:soar_fivespec}
\end{figure*}


\subsection{Masses and Ages} \label{sec:massage}
In order to derive masses, we first adopt ages for each object.  The ages are taken from CASPAR \citepalias{Betti2023} with the process and justification for using star forming region ages described in their Appendix B.  In short, as individual ages are generally highly uncertain \citep{Krolikowski2021}, using ages estimated for (groups within) star forming regions reduces this uncertainty and underlying assumption and provides a (semi-)uniform estimation of the ages for our sample.

The ages for our sample were found in CASPAR \citepalias{Betti2023} by running the Gaia EDR3 kinematic information through the Banyan $\Sigma$ tool \citep{Gagne2018} to retrieve the likely host association. Then the object was assigned the age found from recent population census studies (see Table 7 in \citetalias{Betti2023}). For Taurus, as the star formation history varies across the region, the ages of the individual subgroups found by \citet{Krolikowski2021} were used. We list the star forming region for each object in Table~\ref{tab:observinglog} and the age in Table~\ref{tab:phyprop}.

\begin{figure}[thp]
    \centering
    \includegraphics[width=\linewidth]{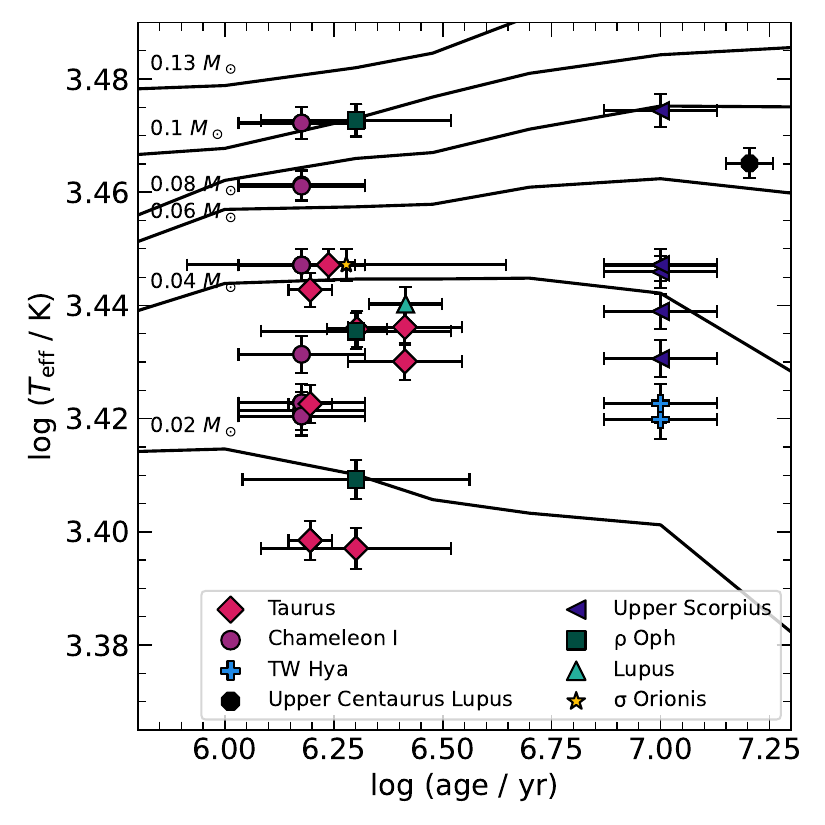}
    \caption{Evolutionary model predictions for effective temperature vs age interpolated over constant mass tracks from \citet{Baraffe2015}. Our BDs are shown as different markers/colors indicating their star forming region. For Taurus (magenta diamond), objects in different age subregions are shown by the same marker/color.} 
    \label{fig:soar_teffage}
\end{figure}

To determine the mass of each object, we compare our derived $T_\mathrm{eff}$ and ages to interpolated mass tracks as a function of temperature and age for \citet{Baraffe2015} evolutionary models, as shown in Fig.~\ref{fig:soar_teffage}.  We interpolate over these tracks to determine the mass of each object. We determine the uncertainty on the mass as the average uncertainty propagating the temperature and age uncertainties over the interpolated mass tracks. 

We do find three of our objects, Cha H$\alpha$ 2, ISO-Oph 102, and USco CTIO 112 have masses that push them above the hydrogen burning limit ($M_*>0.075\ M_\odot$) into the stellar regime: $0.106\pm 0.045\ M_\odot$, $0.090\pm 0.039\ M_\odot$, $0.079\pm 0.022\ M_\odot$, respectively.  Mass estimates for these objects straddle the hydrogen burning limit within $1\sigma$. Cha H$\alpha$ 2 has mass estimates ranging from 0.067~$M_\odot$ \citep{Natta2004} to 0.14~$M_\odot$ \citep{Mohanty2005}. ISO-Oph 102 ranges from 0.06 to 0.15~$M_\odot$ \citep{Natta2004, Gatti2006, Natta2006, Manara2015}, and UScoCTIO 112 has a measurement of 0.062~$M_\odot$ \citepalias{Betti2023}. Therefore, we will continue to treat these objects as high mass BDs/low mass stars on the boundary of the hydrogen burning limit and include them in our analysis.

\subsection{Spectral Type}
As an independent test to help confirm the validity of the best fit spectral types (SpT) (and therefore temperatures), we compare the spectral types found using the atmospheric modeling to those found using observational template fitting.

We utilize the SpeX Prism Library of low temperature M-type field brown dwarfs observed using low resolution spectroscopic observations at 0.80--2.5~$\upmu$m observed with the SpeX spectrograph on the NASA Infrared Telescope Facility \citep{Rayner2003}.  We use \texttt{species} to resample the target spectrum to the same template resolution and find the best fit template and corresponding $A_\mathrm{V}$. The best fit template and therefore spectral type is found by calculating the $G$ statistic \citep{Cushing2008} for each spectral template over a range of $A_\mathrm{V}$ values, and taking the best fit as the template and $A_\mathrm{V}$ which minimizes $G$. We list these spectral types in Appendix~\ref{app:spectraltypes}. We note that the templates are only given to the nearest subclass and therefore have an uncertainty of $\pm1$ subclass.

We find consistent agreement between the two methods, with an average absolute difference between template fitting and atmospheric modeling of $\approx0.4$ spectral classes, and a Pearson correlation coefficient of $r\sim0.72$, indicating very strong agreement.  
We therefore adopt the spectral types found from atmospheric modeling in Section~\ref{sec:model_fitting} as the spectral type of the objects, which are shown in Table~\ref{tab:phyprop}.

\begin{deluxetable*}{lcccccccccc}
\tablecaption{Physical Properties
\label{tab:phyprop}}
\tablewidth{0pt}
\tabletypesize{\footnotesize}
\tablehead{\colhead{Object}  & \colhead{SpT} & \colhead{Age} & \colhead{$d$} & \colhead{$M_*$} & \colhead{$T_\mathrm{eff}$} & \colhead{$A_\mathrm{V}$} & \colhead{$R_*$} & \colhead{$\log g$}  & \colhead{$T_\mathrm{disk}$/$R_\mathrm{disk}$\tablenotemark{+}} & \colhead{$\log L_\mathrm{acc,\ UV}$\tablenotemark{*}}   \\ [-6pt]
\colhead{}  & \colhead{} & \colhead{(Myr)} & \colhead{(pc)} & \colhead{($M_\odot$)} & \colhead{(K)} & \colhead{(mag)} & \colhead{($R_\odot$)} & \colhead{} & \colhead{K/au} & \colhead{}  }
\startdata
2MASS J04390396+2544264 & M7.5 & 2.0 & 139 $\pm$ 2 & 0.033 $\pm$ 0.003 & 2727 $\pm$ 19 & 1.7 & 0.73 $\pm$ 0.03 & 3.7 &   & $-4.77$ [1] \\
2MASS J04414825+2534304 & M7.5 & 2.6 & 137 $\pm$ 2 & 0.029 $\pm$ 0.002 & 2692 $\pm$ 20 & 3.9 & 0.46 $\pm$ 0.03 & 3.5 &   & $-4.19$ [1] \\
2MASS J11011926-7732383 & M7.5 & 1.5 & 185 $\pm$ 4 & 0.029 $\pm$ 0.002 & 2699 $\pm$ 20 & 2.7 & 0.65 $\pm$ 0.04 & 3.5 &   &   \\
2MASS J11013205-7718249 & M8.0 & 1.5 & 180 $\pm$ 8 & 0.024 $\pm$ 0.003 & 2638 $\pm$ 20 & 1.0 & 0.25 $\pm$ 0.04 & 3.6 &   &   \\
2MASS J11020983-3430355 & M8.0 & 10.0 & 58 $\pm$ 0.5 & 0.027 $\pm$ 0.004 & 2629 $\pm$ 20 & 1.6 & 0.29 $\pm$ 0.04 & 3.5 &   & $-6.01$ [2] \\
2MASS J11070324-7610565 & M7.0 & 1.5 & 198 $\pm$ 4 & 0.044 $\pm$ 0.005 & 2799 $\pm$ 18 & 0.1 & 0.52 $\pm$ 0.05 & 4.0 & 813/0.02 &   \\
2MASS J12073346-3932539 & M7.75 & 10.0 & 64 $\pm$ 1 & 0.028 $\pm$ 0.004 & 2646 $\pm$ 20 & 0.9 & 0.28 $\pm$ 0.04 & 3.6 &   & $-5.10$ [2] \\
2MASS J15414081-3345188 & M6.25 & 16.0 & 151 $\pm$ 5 & 0.065 $\pm$ 0.013 & 2918 $\pm$ 17 & 0.3 & 0.25 $\pm$ 0.02 & 4.6 & 880/0.01 & $-4.59$ [3] \\
2MASS J16072382-2211018 & M7.5 & 10.0 & 127 $\pm$ 10 & 0.032 $\pm$ 0.004 & 2695 $\pm$ 20 & 2.5 & 0.20 $\pm$ 0.04 & 3.6 &   & $-4.91$ [4] \\
CFHT-BD-Tau 4 & M7.5 & 2.6 & 139 $\pm$ 3 & 0.033 $\pm$ 0.003 & 2730 $\pm$ 19 & 6.2 & 2.22 $\pm$ 0.02 & 3.5 &   &   \\
Cha H$\alpha$ 1 & M7.75 & 1.5 & 193 $\pm$ 4 & 0.025 $\pm$ 0.003 & 2647 $\pm$ 20 & 1.2 & 0.73 $\pm$ 0.04 & 3.5 &   & $-4.94$ [5] \\
Cha H$\alpha$ 2 & M6.0 & 1.5 & 191 $\pm$ 0.8 & 0.106 $\pm$ 0.045 & 2966 $\pm$ 19 & 3.3 & 1.48 $\pm$ 0.29 & 4.5 &   & $-3.24$ [6] \\
Cha H$\alpha$ 3 & M6.5 & 1.5 & 192 $\pm$ 2 & 0.068 $\pm$ 0.018 & 2892 $\pm$ 17 & 1.5 & 1.19 $\pm$ 0.15 & 4.3 &   &   \\
Cha H$\alpha$ 6 & M6.5 & 1.5 & 186 $\pm$ 2 & 0.068 $\pm$ 0.018 & 2891 $\pm$ 17 & 1.3 & 1.04 $\pm$ 0.15 & 4.3 & 889/0.02 & $-3.73$ [5] \\
Cha H$\alpha$ 7 & M8.0 & 1.5 & 187 $\pm$ 4 & 0.024 $\pm$ 0.004 & 2632 $\pm$ 20 & 2.1 & 0.64 $\pm$ 0.04 & 3.5 &   &   \\
Cha H$\alpha$ 11 & M7.0 & 1.5 & 193 $\pm$ 7 & 0.044 $\pm$ 0.005 & 2799 $\pm$ 18 & 0.4 & 0.45 $\pm$ 0.05 & 4.0 &   & $-4.70$ [7] \\
DENIS-P J160603.9-205644 & M7.0 & 10.0 & 140 $\pm$ 3 & 0.043 $\pm$ 0.003 & 2792 $\pm$ 18 & 0.4 & 0.38 $\pm$ 0.05 & 4.0 &   & $-5.13$ [4] \\
ISO-Oph 032 & M7.5 & 2.0 & 148 $\pm$ 3 & 0.032 $\pm$ 0.003 & 2725 $\pm$ 19 & 1.9 & 1.02 $\pm$ 0.05 & 3.8 & 779/0.05 & $-3.94$ [9] \\
ISO-Oph 102 & M6.0 & 2.0 & 139 $\pm$ 2 & 0.099 $\pm$ 0.039 & 2969 $\pm$ 19 & 4.0 & 0.89 $\pm$ 0.22 & 4.4 & 729/0.03 & $-3.18$ [9] \\
KPNO Tau 4 & M8.75 & 1.6 & 141 $\pm$ 17 & 0.016 $\pm$ 0.006 & 2503 $\pm$ 19 & 5.2 & 0.45 $\pm$ 0.05 & 3.4 &   & $-4.17$ [1] \\
KPNO Tau 6 & M7.75 & 1.6 & 123 $\pm$ 5 & 0.025 $\pm$ 0.003 & 2646 $\pm$ 20 & 2.5 & 0.25 $\pm$ 0.03 & 3.5 &   & $-4.68$ [1] \\
KPNO Tau 7 & M7.25 & 1.6 & 127 $\pm$ 4 & 0.039 $\pm$ 0.003 & 2771 $\pm$ 18 & 1.3 & 0.30 $\pm$ 0.03 & 4.0 & 628/0.03 &   \\
KPNO Tau 12 & M8.0 & 2.0 & 140 $\pm$ 15 & 0.017 $\pm$ 0.01 & 2495 $\pm$ 20 & 3.7 & 0.28 $\pm$ 0.12 & 3.5 & 633/0.02 & $-4.39$ [1] \\
Lup706 & M7.25 & 2.6 & 174 $\pm$ 19 & 0.036 $\pm$ 0.002 & 2755 $\pm$ 19 & 2.1 & 0.48 $\pm$ 0.02 & 4.0 &   & $-4.92$ [10] \\
MHO5 & M7.0 & 1.7 & 146 $\pm$ 1 & 0.044 $\pm$ 0.005 & 2800 $\pm$ 18 & 1.6 & 1.53 $\pm$ 0.04 & 4.1 &   & $-4.30$ [1] \\
Oph J162225-240515A & M7.25 & 10.0 & 130 $\pm$ 4 & 0.038 $\pm$ 0.002 & 2747 $\pm$ 19 & 0 & 0.23 $\pm$ 0.05 & 4.0 & 716/0.01 & $-6.69$ [4] \\
Oph J162225-240515B & M7.0 & 10.0 & 146 $\pm$ 18 & 0.044 $\pm$ 0.004 & 2799 $\pm$ 18 & 1.0 & 0.23 $\pm$ 0.05 & 4.1 & 692/0.01 & $-6.19$ [4] \\
SOri36 & M7.0 & 1.9 & 336 $\pm$ 49 & 0.044 $\pm$ 0.005 & 2800 $\pm$ 18 & 0.7 & 0.44 $\pm$ 0.07 & 4.1 &   & $-4.39$ [11] \\
SR12 c & M8.25 & 2.0 & 125 $\pm$ 25 & 0.020 $\pm$ 0.005 & 2565 $\pm$ 20 & 2.6 & 0.20 $\pm$ 0.10 & 4.0 & 736/0.01 &   \\
UScoCTIO 112 & M5.75 & 10.0 & 164 $\pm$ 2 & 0.079 $\pm$ 0.022 & 2981 $\pm$ 20 & 0.2 & 0.4 $\pm$ 0.06 & 4.5 & 784/0.01 & $-5.29$ [4] \\
UScoCTIO 113 & M7.0 & 10.0 & 122 $\pm$ 1 & 0.044 $\pm$ 0.004 & 2800 $\pm$ 18 & 0.8 & 0.26 $\pm$ 0.05 & 4.4 &   &   \\
UScoCTIO 128 & M7.0 & 10.0 & 135 $\pm$ 3 & 0.044 $\pm$ 0.004 & 2800 $\pm$ 18 & 1.3 & 0.20 $\pm$ 0.05 & 4.4 &   & $-4.66$ [4] \\
\enddata
\tablerefs{For objects with UV excess: [1] \citet{Herczeg2008}, [2] \citet{Venuti2019}, [3] \citet{Alcala2017}, [4] \citet{Herczeg2009}, [5] \citet{Manara2016}, [6] \citet{Manara2017}, [7] \citet{Almendros-Abad2024}, [8] \citet{Claes2024}, [9] \citet{Manara2015}, [10] \citet{Alcala2014}, [11] \citet{Rigliaco2011} }
\tablenotetext{*}{$L_\mathrm{acc}$ measured using Balmer excess emission reported in literature.}  An empty cell indicates no measurement has been made. 
\tablenotetext{+}{Effective temperature and radius corresponding to the area of the disk inner rim. Empty cell indicates the object was best fit without a disk.}
\end{deluxetable*}


\section{Balmer Excess Sample} \label{sec:balmer}
For stars, as accreting material shocks on the photosphere, it releases high energy photons that are absorbed and radiated as optical and infrared continuum excess \citep{Calvet1998}.  The shock region produces little to no line emission due to high enough temperature that hydrogen is ionized, with the majority of the line emission comeing from funnel flows in a traditional magnetospheric accretion model. The relative fraction of $L_\mathrm{acc}$ from line emission at the shock is $\lesssim 10\%$ compares to the excess continuum in T-Tauri stars \citep{Alcala2014}.

However, the emission in excess of the photosphere is easily detected in the Balmer continuum region ($\lambda<364.6$~nm). Measurements of Balmer-excess-derived luminosity have traditionally been assumed to well-approximate the total accretion luminosity of a star \citep[e.g., see][]{Valenti1993, Gullbring1998, Herczeg2008, Alcala2014}, as the line emission contribution has been found to be negligible compared to that of the accretion continuum.  

We apply this same assumption to the BDs in our sample, though we note that the fraction of total accretion luminosity contributed by line emission has been shown to vary in negligibility for BDs \citep[see][]{Hashimoto2025}, thus this assumption might not be equally valid across our sample. We discuss this further in Section~\ref{sec:lineratios}.   

In Table \ref{tab:phyprop}, we assemble Balmer excess accretion luminosity measurements for the objects in our sample from the literature.  In total, 24 of our objects (75\% of our sample of 32) have previously-published continuum excess measurements. We note that the objects without previously-constrained continuum excess measurements cannot be used to derive the empirical relationships we outline in Section~\ref{sec:soar_resultsscale}, but can be used for our line ratio analysis in Sections~\ref{sec:mdot}--\ref{sec:lineratios}. We also note that our emission line measurements are not simultaneous with the Balmer excess measurements, thus we cannot control for intrinsic variation in accretion rates for these objects.

As our accretion continuum luminosity measurements come from eleven different studies, we verify that the methodologies to derive $L_\mathrm{acc}$ are consistent among them. We find that the accretion luminosity measurements in the relevant works were all calculated following either \citet{Herczeg2008} or \citet{Manara2013b}. In both of those studies, $L_\mathrm{acc}$ is found by fitting observed spectra with a linear combination of a stellar photospheric template and an isothermal hydrogen slab model from \citet{Valenti1993}.  The accretion continuum luminosity is approximated by fitting the gas temperature, density, slab thickness, turbulent velocity, and filling factor of the accretion slab, with the gas temperature directly determining the size of the Balmer excess. The spectral types reported in the literature for the objects in our sample are also consistent with those that we derive to within 0.5--1~subclass.

We scale $L_\mathrm{acc}$ values reported in the literature to account for differences in their previously assumed and Gaia DR3 measured distances. This correction is relatively small, with an average scaling factor of $0.99\pm0.19$.

\begin{figure}[thp]
    \centering
    \includegraphics[width=\linewidth]{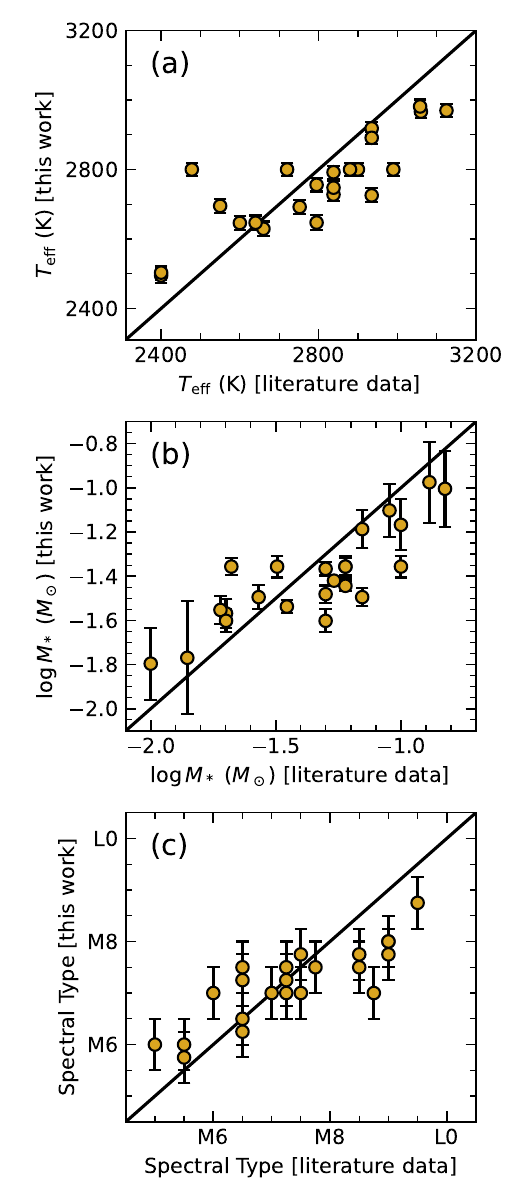}
    \caption{Comparison between the effective temperature (a), mass (b), and spectral type (c) found for our work and the literature stellar parameters values for objects with Balmer excess measurements.}
    \label{fig:compare}
\end{figure}

Finally, we compare our best fit stellar parameters to literature values. We find consistent agreement for effective temperature, mass, and spectral type, with residual standard deviations of $\sigma_{T_\mathrm{eff}} \sim 120$ K, $\sigma_{M_*} \sim 0.18$ dex, and $\sigma_\mathrm{SpT} \sim 0.5$ class, respectively. Correlations between our best-fit values and those reported in the literature are shown in Fig.~\ref{fig:compare}. Given the small sample size, we estimate consistency with a Student \textit{t}-test and find the two populations have a \textit{t}-statistic of 0.65 with a \textit{p}-value of 0.53, failing to reject the null hypothesis that the populations are distinct.  This corresponds to the two populations being within 0.64$\sigma$ of each other, on average, and suggests they are broadly consistent.

\section{Measuring Emission Line Fluxes} \label{sec:soar_emission}
We compute the line fluxes ($F_\mathrm{line}$) and luminosities ($L_\mathrm{line}$) for each extinction-corrected emission line using \texttt{species}.   
Following \citet{Betti2022b} and \citet{Marleau2024}, we compute the line fluxes by integrating under a best-fit Gaussian profile and masking out the emission line after subtracting a cubic fit to the local continuum. The best-fit Gaussian is found using the nested sampling algorithm \texttt{UltraNest}, which finds the best fit to the amplitude, mean, and standard deviation of the Gaussian. We report the line fluxes in Table~\ref{tab:soar_accretion}.
 
Following \citet{Alcala2017}, \citet{Betti2022b}, and \citet{Fiorellino2025}, we compute the line flux uncertainty as 
\begin{equation}
    \sigma_F = \sqrt{N_\mathrm{pix}} \times F_\mathrm{noise} \times \Delta \lambda, 
\end{equation}
where $N_\mathrm{pix}$ is the number of pixels within $3\times$ the Gaussian fitted FWHM, $F_\mathrm{noise}$ is the rms of the local continuum, and $\Delta \lambda$ is the wavelength resolution per pixel at each line. 
For all non-detected lines, we calculate the upper limit of $F_\mathrm{line}$ as $F_\mathrm{line}^\mathrm{upp}=3\sigma_F$.
We then compute line luminosities for each line as $L_\mathrm{line}=4\pi d^2 F_\mathrm{line}$, where $d$ is the Gaia DR3 distance to each object, as reported in Table~\ref{tab:phyprop}. 

Of the 32 BDs in our sample, 20 (56\%) have Pa$\gamma$ detections, 15 (42\%) have Pa$\beta$ detections, and 2 (5\%) have Br$\gamma$ detections (ISO-Oph 102 and KPNO Tau 6; see Appendix~\ref{app:BrG_accretion}). Br$\gamma$, inherently weaker than the Paschen lines, has been found to be difficult to detect  from the ground for low mass objects \citep{Natta2004}. We also find 26 (72\%) detections of He~\textsc{i} $\lambda$\,10830 (blended) triplet (see Appendix~\ref{app:spectral_lines}); due to the complex nature of the origin of this line in young substellar objects \citep[the feature may be produced in the active stellar chromosphere, in infalling and outflowing gas, or show as absorption by the wind; see][and references therein]{Erkal2022}, analyzing this line is beyond the scope of this paper.

\begin{figure}[thp]
    \centering
    \includegraphics[width=\linewidth]{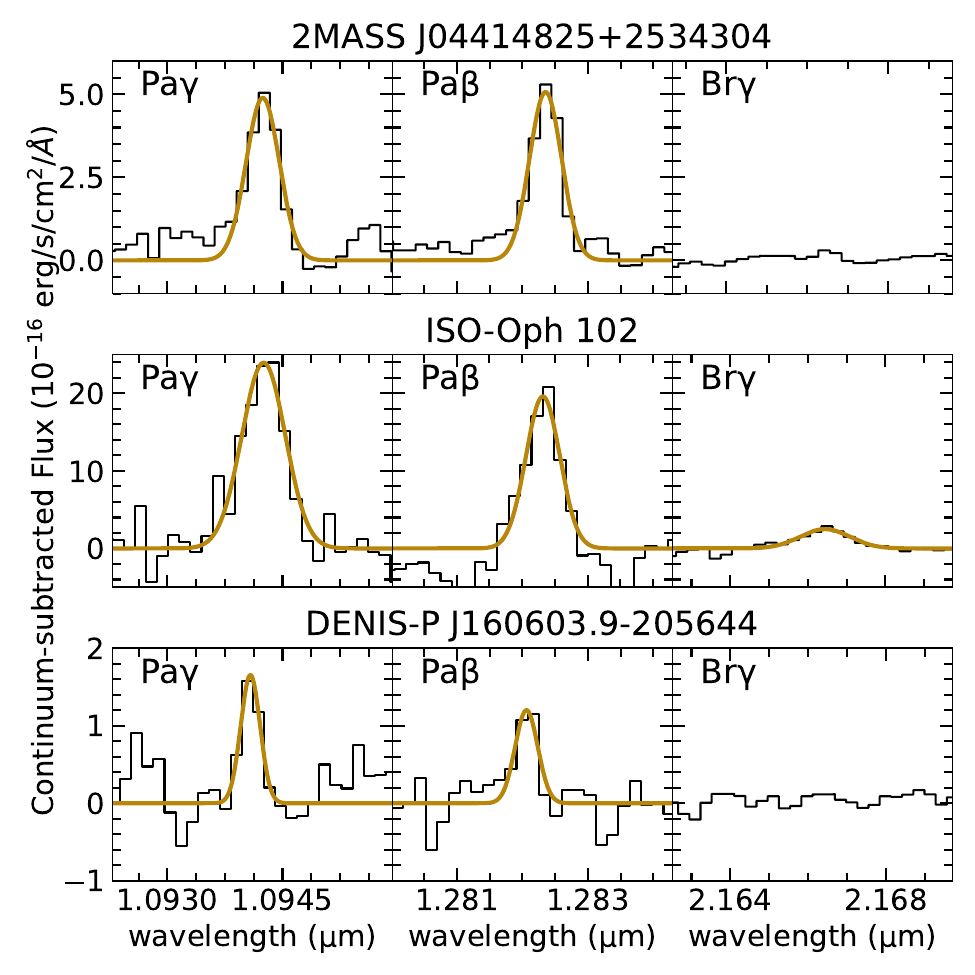}
    \caption{Example of observed Pa$\gamma$ (left), Pa$\beta$ (center) and Br$\gamma$ lines (black) fitted with Gaussian profiles (gold) for three BDs: 2MASS J04414875+2534304 (top), ISO-Oph 102 (middle), and DENIS-P J160603.9-205644 (bottom).}
    \label{fig:soar_emissionlineexample}
\end{figure}

We show examples of these detections for Pa$\beta$, Pa$\gamma$, and Br$\gamma$ in Fig.~\ref{fig:soar_emissionlineexample} for 2MASS J04414825+2534304 (M7.5, top), ISO-Oph 102 (M6, middle), and DENIS-P J160603.9-205644 (M7, bottom).  Pa$\gamma$ and Pa$\beta$ are easily detected in all three objects, while Br$\gamma$ is faint in ISO-Oph 102 and undetected in the other two objects.  In Figures~\ref{fig:spectralines1}--\ref{fig:spectralines3} of Appendix~\ref{app:spectral_lines} we show the emission lines and best fit Gaussian profiles for each observation. 


\subsection[Accretion in Objects with no NIR H I detection]{Accretion in objects with no NIR H~\textsc{i} detection}

Ten objects have no NIR hydrogen line detections, with 3$\sigma$ upper limits on \PaB or \BrG around $F_\mathrm{line}\sim1$--10~W/m$^2$ (see Table~\ref{tab:soar_accretion}). However, this does not rule out that accretion is occurring in these objects, as the emitted lines could be permanently or temporarily below our detection threshold.  For example, \citet{Demars2026} found up to $\sim100$\%\ variability in the Balmer-line emission at the 13~$M_{Jup}$ companion Delorme 1 AB(b) over $\sim$weekly timescales. Multi-epoch monitoring using an NIR spectrograph with deeper sensitivity is necessary to assess these possibilities.    
In fact, from detections of other emission lines or previously measured Balmer continuum excess, we can determine that these objects are likely accreting. Therefore, we include the upper limits on their emission in our analysis.  

USco\-CTIO 128 shows no line emission in its spectrum; however, it has a known UV continuum excess \citep{Herczeg2009}. This indicates that while there is ongoing accretion, it is likely below our observation's detection threshold. 

The other nine objects without \BrG or \PaB emission show strong He~\textsc{i}~$\lambda$\,10830 features (see Appendix~\ref{app:spectral_lines}).  Of those, two show P Cygni profiles (2MASS J04390396+2544264, 2MASS J16072382-2211018), three show strong emission (MHO 5, UScoCTIO 112, UScoCTIO 113), one shows strong redshifted emission (S Ori 36), two shows absorption (Cha H$\alpha$ 3, 2MASS J11013205-7718249), and one shows blueshifted absorption (Cha H$\alpha$ 6). 

Red-shifted emission or P Cygni profiles are indicative of accretion powered stellar or disk winds \citep{Edwards2006}.   Redshifted absorption can come from magnetospheric infall in low-veiling systems, where the blueshifted emission is too faint to be detected over the continuum \citep{Edwards2006, Fischer2008}.  For Cha H$\alpha$ 6, \citet{Edwards2006} attributed blueshifted absorption to the accretion disk blocking a receding flow and suppressing redward emission. 2MASS J11013205-7718249 is strongly dominated by winds with strong absorption superimposed on its H$\alpha$ emission, indicating strong mass loss associated with accretion \citep{Muzerolle2005}. 
MHO 5 is a known accretor with a H$\alpha$ 10\% width less than 200~km/s and no detections in other hydrogen emission lines; however strong [O~\textsc{i}] $\lambda$\,6300 has been detected, which is associated with outflows \citep{Muzerolle2003, Mohanty2005}. With strong red-shifted emission in the He~\textsc{i} $\lambda$\,10830 line, which is likely coming from winds \citep{Erkal2022} and [O~\textsc{i}] emission from outflows, there is clear indirect evidence that this object should be accreting.  

Therefore, for these nine objects, although they show no hydrogen emission indicative of ongoing accretion, the He~\textsc{i} $\lambda$\,10830 feature gives an indirect but strong indication that they are active accretors.

\begin{deluxetable*}{lcccccccccc}
\tablecaption{Pa$\beta$ and Pa$\gamma$ Accretion Rates
\label{tab:soar_accretion}}
\tablewidth{0pt}
\tabletypesize{\scriptsize}
\tablehead{
\colhead{Name} & \colhead{Date*} & \colhead{$F_\mathrm{Pa\gamma}$} & \colhead{$\log L_\mathrm{line, Pa\gamma}$} & \colhead{$\log L_\mathrm{acc, Pa\gamma}$} & \colhead{$\log \dot{M}_\mathrm{Pa\gamma}$} & \colhead{$F_\mathrm{Pa\beta}$} & \colhead{$\log L_\mathrm{line, Pa\beta}$} & \colhead{$\log L_\mathrm{acc, Pa\beta}$} & \colhead{$\log \dot{M}_\mathrm{Pa\beta}$} & \colhead{$\log \dot{M}_\mathrm{avg}$}  \\[-6pt]
\colhead{} & \colhead{} & \colhead{($10^{-19}$ W/m$^2$)} & \colhead{($L_\odot$)} & \colhead{($L_\odot$)} & \colhead{($M_\odot$/yr)} & \colhead{($10^{-19}$ W/m$^2$)} & \colhead{($L_\odot$)} & \colhead{($L_\odot$)} & \colhead{($M_\odot$/yr)} & \colhead{($M_\odot$/yr)}}
\startdata	
2MASS J04390396+2544264 & 2021-10-25 & $<8.88$ & $<-6.26$ & $<-4.78$ & $<-10.87$ & $<6.72$ & $<-6.38$ & $<-4.77$ & $<-10.85$ & $<-10.86$ \\
2MASS J04390396+2544264 & 2021-11-03 & $<15.4$ & $<-6.02$ & $<-4.51$ & $<-10.59$ & $<12.0$ & $<-6.13$ & $<-4.5$ & $<-10.58$ & $<-10.59$ \\
2MASS J04414825+2534304 &  & $26.5 \pm 1.81$ & $-5.81 \pm 0.03$ & $-4.27 \pm 0.28$ & $-10.52 \pm 0.29$ & $31.1 \pm 1.7$ & $-5.74 \pm 0.03$ & $-4.08 \pm 0.23$ & $-10.33 \pm 0.24$ & $-10.42 \pm 0.22$ \\
2MASS J11011926-7732383 &  & $4.49 \pm 2.49$ & $-6.31 \pm 0.24$ & $-4.84 \pm 0.28$ & $-10.93 \pm 0.29$ & $<3.4$ & $<-6.43$ & $<-4.83$ & $<-10.91$ & $-10.93 \pm 0.29$ \\
2MASS J11013205-7718249 & 2022-03-18 & $<1.35$ & $<-6.86$ & $<-5.46$ & $<-11.92$ & $<1.25$ & $<-6.9$ & $<-5.33$ & $<-11.78$ & $<-11.85$ \\
2MASS J11013205-7718249 & 2022-03-19 & $<2.94$ & $<-6.52$ & $<-5.08$ & $<-11.54$ & $<2.12$ & $<-6.67$ & $<-5.08$ & $<-11.54$ & $<-11.54$ \\
2MASS J11020983-3430355 &  & $11.6 \pm 3.76$ & $-6.89 \pm 0.14$ & $-5.5 \pm 0.28$ & $-11.93 \pm 0.3$ & $11.2 \pm 2.24$ & $-6.91 \pm 0.09$ & $-5.34 \pm 0.23$ & $-11.78 \pm 0.25$ & $-11.85 \pm 0.23$ \\
2MASS J11070324-7610565 &  & $2.56 \pm 0.56$ & $-6.49 \pm 0.1$ & $-5.04 \pm 0.28$ & $-11.42 \pm 0.29$ & $<1.96$ & $<-6.61$ & $<-5.01$ & $<-11.39$ & $-11.42 \pm 0.29$ \\
2MASS J12073346-3932539 &  & $12.4 \pm 2.62$ & $-6.79 \pm 0.09$ & $-5.38 \pm 0.28$ & $-11.86 \pm 0.3$ & $12.3 \pm 1.42$ & $-6.79 \pm 0.05$ & $-5.22 \pm 0.23$ & $-11.69 \pm 0.25$ & $-11.77 \pm 0.23$ \\
2MASS J15414081-3345188 &  & $1.4 \pm 0.52$ & $-7.0 \pm 0.16$ & $-5.61 \pm 0.28$ & $-12.5 \pm 0.3$ & $0.72 \pm 0.3$ & $-7.29 \pm 0.18$ & $-5.75 \pm 0.23$ & $-12.64 \pm 0.25$ & $-12.56 \pm 0.27$ \\
2MASS J16072382-2211018 &  & $<3.44$ & $<-6.77$ & $<-5.36$ & $<-12.04$ & $<2.9$ & $<-6.85$ & $<-5.27$ & $<-11.96$ & $<-12.0$ \\
CFHT-BD-Tau 4 &  & $66.5 \pm 26.2$ & $-5.39 \pm 0.17$ & $-3.8 \pm 0.28$ & $-9.21 \pm 0.29$ & $<78.0$ & $<-5.32$ & $<-3.62$ & $<-9.04$ & $-9.21 \pm 0.29$ \\
Cha Ha 1 & 2021-05-24 & $7.09 \pm 1.73$ & $-6.08 \pm 0.11$ & $-4.57 \pm 0.28$ & $-10.54 \pm 0.29$ & $<4.93$ & $<-6.23$ & $<-4.61$ & $<-10.58$ & $-10.54 \pm 0.29$ \\
Cha Ha 1 & 2022-03-18 & $5.56 \pm 1.83$ & $-6.18 \pm 0.14$ & $-4.69 \pm 0.28$ & $-10.66 \pm 0.29$ & $3.12 \pm 1.06$ & $-6.43 \pm 0.15$ & $-4.83 \pm 0.23$ & $-10.79 \pm 0.24$ & $-10.72 \pm 0.27$ \\
Cha Ha 1 & 2022-03-19 & $<10.5$ & $<-5.91$ & $<-4.38$ & $<-10.35$ & $<8.55$ & $<-5.99$ & $<-4.36$ & $<-10.32$ & $<-10.33$ \\
Cha Ha 2 & 2021-10-24 & $<19.0$ & $<-5.66$ & $<-4.11$ & $<-10.31$ & $<17.6$ & $<-5.7$ & $<-4.03$ & $<-10.23$ & $<-10.27$ \\
Cha Ha 2 & 2022-01-22 & $20.5 \pm 4.19$ & $-5.63 \pm 0.09$ & $-4.07 \pm 0.28$ & $-10.27 \pm 0.35$ & $<10.8$ & $<-5.91$ & $<-4.26$ & $<-10.46$ & $-10.27 \pm 0.35$ \\
Cha Ha 3 &  & $<12.7$ & $<-5.82$ & $<-4.29$ & $<-10.42$ & $<9.27$ & $<-5.96$ & $<-4.32$ & $<-10.46$ & $<-10.44$ \\
Cha Ha 6 &  & $<8.55$ & $<-6.03$ & $<-4.52$ & $<-10.73$ & $<8.49$ & $<-6.03$ & $<-4.39$ & $<-10.6$ & $<-10.66$ \\
Cha Ha 7 & 2022-03-18 & $6.09 \pm 2.31$ & $-6.17 \pm 0.17$ & $-4.68 \pm 0.28$ & $-10.69 \pm 0.29$ & $3.89 \pm 2.16$ & $-6.37 \pm 0.24$ & $-4.75 \pm 0.23$ & $-10.76 \pm 0.24$ & $-10.73 \pm 0.26$ \\
Cha Ha 7 & 2022-03-19 & $3.78 \pm 1.96$ & $-6.38 \pm 0.23$ & $-4.91 \pm 0.28$ & $-10.92 \pm 0.29$ & $<3.65$ & $<-6.39$ & $<-4.78$ & $<-10.79$ & $-10.92 \pm 0.29$ \\
Cha Ha 11 & 2021-01-23 & $3.34 \pm 0.94$ & $-6.41 \pm 0.13$ & $-4.95 \pm 0.28$ & $-11.4 \pm 0.29$ & $<1.87$ & $<-6.66$ & $<-5.08$ & $<-11.52$ & $-11.4 \pm 0.29$ \\
Cha Ha 11 & 2022-02-18 & $<1.28$ & $<-6.83$ & $<-5.42$ & $<-11.86$ & $<1.0$ & $<-6.93$ & $<-5.37$ & $<-11.81$ & $<-11.84$ \\
DENIS-P J160603.9-205644 &  & $5.24 \pm 1.21$ & $-6.49 \pm 0.1$ & $-5.04 \pm 0.28$ & $-11.56 \pm 0.29$ & $5.26 \pm 1.14$ & $-6.49 \pm 0.1$ & $-4.89 \pm 0.23$ & $-11.4 \pm 0.24$ & $-11.47 \pm 0.23$ \\
ISO-Oph 032 & 2020-06-30 & $31.5 \pm 10.7$ & $-5.65 \pm 0.15$ & $-4.1 \pm 0.28$ & $-9.99 \pm 0.29$ & $35.2 \pm 5.73$ & $-5.61 \pm 0.07$ & $-3.93 \pm 0.23$ & $-9.83 \pm 0.24$ & $-9.9 \pm 0.23$ \\
ISO-Oph 032 & 2021-05-24 & $43.0 \pm 5.1$ & $-5.52 \pm 0.05$ & $-3.94 \pm 0.28$ & $-9.84 \pm 0.29$ & $59.4 \pm 6.92$ & $-5.38 \pm 0.05$ & $-3.69 \pm 0.23$ & $-9.59 \pm 0.24$ & $-9.69 \pm 0.22$ \\
ISO-Oph 102 & 2020-06-29 & $171.0 \pm 11.4$ & $-4.97 \pm 0.03$ & $-3.33 \pm 0.28$ & $-9.78 \pm 0.35$ & $127.0 \pm 12.8$ & $-5.1 \pm 0.05$ & $-3.39 \pm 0.23$ & $-9.85 \pm 0.31$ & $-9.81 \pm 0.27$ \\
ISO-Oph 102 & 2021-05-24 & $172.0 \pm 16.1$ & $-4.97 \pm 0.04$ & $-3.32 \pm 0.28$ & $-9.78 \pm 0.35$ & $156.0 \pm 13.3$ & $-5.01 \pm 0.04$ & $-3.29 \pm 0.23$ & $-9.75 \pm 0.31$ & $-9.76 \pm 0.26$ \\
KPNO Tau 4 & 2021-02-04 & $<13.7$ & $<-6.12$ & $<-4.62$ & $<-10.62$ & $16.6 \pm 2.75$ & $-6.03 \pm 0.13$ & $-4.4 \pm 0.23$ & $-10.4 \pm 0.29$ & $-10.4 \pm 0.29$ \\
KPNO Tau 4 & 2021-10-30 & $<8.55$ & $<-6.32$ & $<-4.85$ & $<-10.86$ & $<5.17$ & $<-6.54$ & $<-4.94$ & $<-10.95$ & $<-10.9$ \\
KPNO Tau 6 &  & $11.9 \pm 1.1$ & $-6.25 \pm 0.06$ & $-4.77 \pm 0.28$ & $-11.24 \pm 0.29$ & $15.2 \pm 0.93$ & $-6.15 \pm 0.05$ & $-4.52 \pm 0.23$ & $-10.99 \pm 0.24$ & $-11.1 \pm 0.22$ \\
KPNO Tau 7 &  & $<3.78$ & $<-6.71$ & $<-5.29$ & $<-11.87$ & $4.68 \pm 0.65$ & $-6.62 \pm 0.07$ & $-5.03 \pm 0.23$ & $-11.61 \pm 0.24$ & $-11.61 \pm 0.24$ \\
KPNO Tau 12 &  & $8.43 \pm 1.0$ & $-6.29 \pm 0.11$ & $-4.81 \pm 0.28$ & $-11.08 \pm 0.42$ & $10.5 \pm 1.1$ & $-6.19 \pm 0.1$ & $-4.57 \pm 0.23$ & $-10.83 \pm 0.39$ & $-10.94 \pm 0.29$ \\
Lup706 &  & $12.9 \pm 1.73$ & $-5.93 \pm 0.11$ & $-4.41 \pm 0.28$ & $-10.74 \pm 0.29$ & $19.2 \pm 2.29$ & $-5.76 \pm 0.11$ & $-4.1 \pm 0.23$ & $-10.43 \pm 0.23$ & $-10.56 \pm 0.21$ \\
MHO5 &  & $<40.4$ & $<-5.56$ & $<-3.99$ & $<-9.78$ & $<33.3$ & $<-5.64$ & $<-3.97$ & $<-9.77$ & $<-9.77$ \\
Oph J162225-240515A &  & $1.73 \pm 0.48$ & $-7.03 \pm 0.12$ & $-5.65 \pm 0.28$ & $-12.35 \pm 0.3$ & $<1.69$ & $<-7.04$ & $<-5.48$ & $<-12.18$ & $-12.35 \pm 0.3$ \\
Oph J162225-240515B &  & $3.16 \pm 1.15$ & $-6.75 \pm 0.19$ & $-5.34 \pm 0.28$ & $-12.11 \pm 0.3$ & $<1.42$ & $<-7.1$ & $<-5.55$ & $<-12.32$ & $-12.11 \pm 0.3$ \\
SOri36 &  & $<2.49$ & $<-6.14$ & $<-4.65$ & $<-11.11$ & $<2.17$ & $<-6.21$ & $<-4.58$ & $<-11.04$ & $<-11.07$ \\
SR12 c &  & $3.29 \pm 0.6$ & $-6.79 \pm 0.19$ & $-5.38 \pm 0.28$ & $-11.86 \pm 0.37$ & $2.47 \pm 0.31$ & $-6.92 \pm 0.18$ & $-5.35 \pm 0.23$ & $-11.83 \pm 0.33$ & $-11.84 \pm 0.27$ \\
UScoCTIO 112 &  & $<3.39$ & $<-6.54$ & $<-5.09$ & $<-11.85$ & $<3.54$ & $<-6.52$ & $<-4.92$ & $<-11.68$ & $<-11.76$ \\
UScoCTIO 113 &  & $<4.94$ & $<-6.63$ & $<-5.2$ & $<-11.91$ & $<3.4$ & $<-6.8$ & $<-5.22$ & $<-11.93$ & $<-11.92$ \\
UScoCTIO 128 &  & $<2.87$ & $<-6.78$ & $<-5.37$ & $<-12.19$ & $<2.22$ & $<-6.89$ & $<-5.32$ & $<-12.14$ & $<-12.17$ \\
\enddata
\tablenotetext{*}{Date used only to distinguish multi-epoch observations.  See Table~\ref{tab:observinglog} for full observing log.}
\end{deluxetable*}

\section{Accretion Properties of Brown Dwarfs} \label{sec:soar_accretion}

\subsection{Accretion versus Line Luminosity BD Relationships} \label{sec:soar_resultsscale}

Previous relationships used to scale individual line luminosities to accretion luminosities have primarily focused on T-Tauri stars \citep[e.g.][]{Rigliaco2012, Salyk2013, Alcala2014, Alcala2017,Fiorellino2025} with few studies focused on brown dwarfs \citep[e.g.][]{Natta2004, Herczeg2008}, and only theoretical studies focused on planets \citep{Aoyama2021,Marleau2022b}. These scaling relationships are essential to accurately measure accretion rates from line luminosities. Traditionally, stellar empirical relationships has been used across the whole mass regime, down to planetary masses.   

However, in \citetalias{Betti2023}, we noted that the mass and age of the star appear to have a large impact on the scatter seen in the $\dot M$--$M_*$ relationship in the substellar regime, and we pointed out an offset between accretion rates measured from continuum excesses and line luminosities. We hypothesized that this offset could result from using scaling relationships measured for stars which are not applicable to the substellar regime.  In this work, we therefore calculate new $L_\mathrm{acc}-L_\mathrm{line}$ relationships for our brown dwarf sample and study the effect that these scaling relations have on the apparent scatter in $\dot M$ for objects of a given mass.  Due to a relatively small sample size, we do not separate by age, although this should be investigated with larger surveys to confirm an age dependence.

\begin{figure*}[htp]
    \centering
    \includegraphics[width=\linewidth]{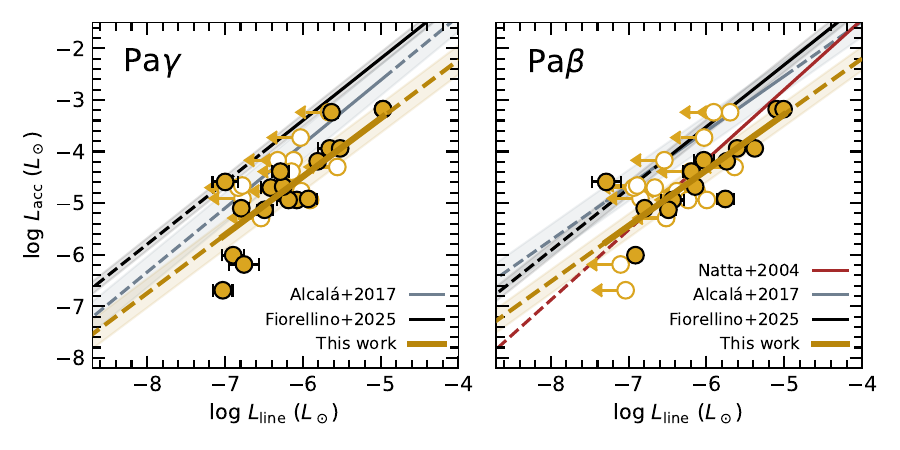}
    \caption{Relationship between $L_\mathrm{acc}$ and $L_\mathrm{line}$ for Pa$\gamma$ (left) and Pa$\beta$ (right) for BDs (gold line).  Upper limits are unfilled circles.  The stellar empirical relationship of \citet{Alcala2017} and \citet{Fiorellino2025}, and the stellar/substellar empirical relationship of \citet{Natta2004} are shown by dark gray, black, and red lines, respectively.  The 1$\sigma$ uncertainties on the fits are given by light colored bands.  
    Dashed lines identify extrapolations of the fits beyond the range covered by the respective dataset on which they are based}. 
    \label{fig:soar_scalingrelation}
\end{figure*}

We focus on estimating brown dwarf scaling relations for the Pa$\gamma$ and Pa$\beta$ emission lines, where we have a significant number of detections. We perform a Bayesian hierarchical linear regression taking into account both measurement errors in $L_\mathrm{line}$ and $L_\mathrm{acc}$ as well as the upper limits in $L_\mathrm{line}$ using a Markov chain Monte Carlo sampler from the PyMC package \citep{pymc}.  

The best-fit linear relationships for $L_\mathrm{line}$--$L_\mathrm{acc}$ are shown in Fig.~\ref{fig:soar_scalingrelation}. For Pa$\beta$, it is:
\begin{equation}\label{eqn1}
    \log L_\mathrm{acc} = 1.08 \log_{10} L_\mathrm{Pa\beta} + 2.13,
\end{equation}%
with a 1$\sigma$ standard deviation on the fit of 0.23 and Bayesian correlation coefficient of $R^2=0.78$. For Pa$\gamma$, it is:  
\begin{equation}\label{eqn2}
    \log L_\mathrm{acc} = 1.13 \log_{10} L_\mathrm{Pa\gamma} + 2.29,
\end{equation}%
with a 1$\sigma$ standard deviation on the fit of 0.28 and $R^2=0.76$.  

Both Pa$\beta$ and Pa$\gamma$ have correlation factors $> 0.7$, indicating strong linear correlations with \Lacc.    The formal error bars found from the best fit for both relationships are $\pm 0.20$ on the slope and $\pm 1.2$ on the intercept. Following \citet{Aoyama2021}, we adopt the standard deviation of the fit as the uncertainty in calculating and propagating errors from $L_\mathrm{acc}$.

In Fig.~\ref{fig:soar_scalingrelation}, we contrast the best-fit stellar empirical relationships from \citet{Alcala2017}, an updated version of the relationship from \citet{Fiorellino2025}, and the BD $L_\mathrm{acc}-L_{\mathrm{Pa}\beta}$ relationship from \citet{Natta2004} with our derived relation. Our $L_\mathrm{acc}-L_\mathrm{line}$ relationships have similar slopes $m$ relative to \citet[][$m=1.06$ for Pa$\beta$ and $m=1.24$ for Pa$\gamma$]{Alcala2017} and \citet[][$m=1.2$ for Pa$\beta$ and Pa$\gamma$]{Fiorellino2025}, but slightly lower intercepts $b$ ($b_{\rm Pa\beta}=2.76$, $b_{\rm Pa\gamma}=3.58$,  \citealp{Alcala2017}; and $b_{\rm Pa\beta}=3.68$, $b_{\rm Pa\gamma}=3.8$, \citealp{Fiorellino2025}).

We expect the accretion energy for BDs to be lower than T-Tauri stars due to material falling onto the BDs at lower free fall velocities \citep{Aoyama2021}.  The resulting shock will then radiate less accretion continuum excess compared to higher mass stars. This, in turn, will decrease the amount of accretion luminosity associated with a given observed line luminosity, and can explain the lower intercepts we see in our relationships compared to the stellar \citet{Alcala2017} and \citet{Fiorellino2025} ones.      


\subsection{Mass Accretion Rate}\label{sec:mdot}

Using the BD $L_\mathrm{acc}$--$L_\mathrm{line}$ scaling relationships we derived, we calculate mass accretion rates for our sample as
\begin{equation}
    \dot M = \left(1-\frac{R_*}{R_\mathrm{in}}\right)^{-1} \frac{L_\mathrm{acc}R_*}{GM_*},
\end{equation}
where $R_*$ is the radius of the BD, $R_\mathrm{in}$ is the inner disk radius \citep[assumed to be $5R_*$, e.g.][but see Section~\ref{sec:vff}]{Gullbring1998, Herczeg2008, Rigliaco2012, Alcala2017}, $M_*$ is the object mass, and $L_\mathrm{acc}$ is the accretion luminosity derived from Equations~\ref{eqn1} and~\ref{eqn2}.  We calculate the accretion rates using the physical parameters ($M_*$, $R_*$) obtained from model fitting (Sec.~\ref{sec:model_fitting}) listed in Table~\ref{tab:phyprop}.  We find the accretion rates vary from $2.73\times 10^{-13}\ M_\odot\ \mathrm{yr}^{-1}$  to $6.16\times 10^{-10}\ M_\odot\ \mathrm{yr}^{-1}$ across the BD mass regime with an average accretion rate uncertainty of $\sim0.26$ dex.  We list the accretion properties in Table~\ref{tab:soar_accretion} for Pa$\gamma$ and Pa$\beta$.

For our sample, we find that the average difference in accretion rate between Pa$\gamma$ and Pa$\beta$ is $\sim0.24$ dex.
This difference is far smaller than the $\sim0.8$ dex variability seen previously for various lines (including Balmer series lines) in BDs within one night for different emission lines  \citepalias{Betti2023}, and significantly below the 2--3 dex scatter seen in $\dot M$ for a given mass.
 Unless otherwise specified, we use the average accretion rate of the two lines if both are detected, the detected rate if only one line is detected, or the average of both upper limits for no detections. This is given in the $\log \dot M_\mathrm{avg}$ column in Table~\ref{tab:soar_accretion}.  

\begin{figure*}[htp]
    \centering
    \includegraphics[width=\linewidth]{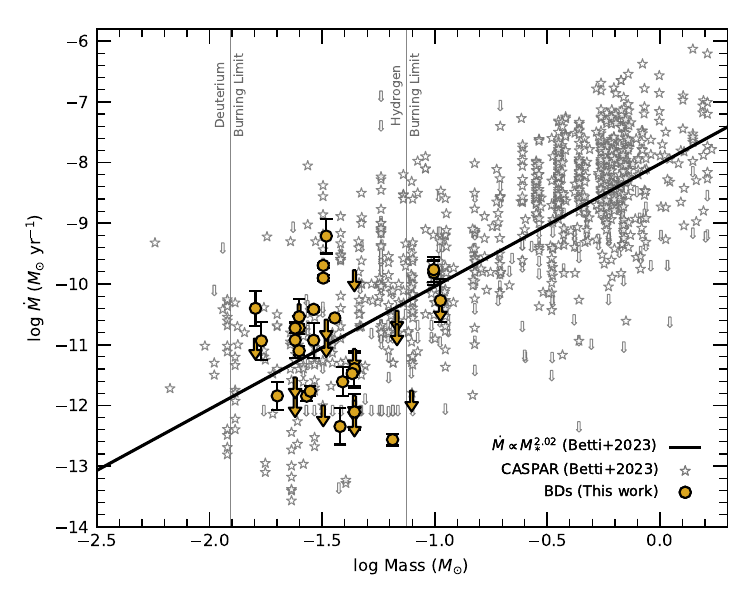}
    \caption{$\dot M$--$M_*$ relation for our sample (gold).  We show the CASPAR sample \citepalias{Betti2023} as white stars (white arrows for upper limits), and the $\dot M \propto M_*^{2.02}$ relationship from CASPAR for comparison (black line). The vertical gray lines indicate the hydrogen and deuterium burning limits.}
    \label{fig:soar_MMdot}
\end{figure*}

 In Fig.~\ref{fig:soar_MMdot}, we plot our results showing the average accretion rate for each object as a function of mass overlaid with the full CASPAR sample \citepalias{Betti2023}. As discussed in Section~\ref{sec:intro}, this is a database of $\sim1000$ objects taken from 46 studies in the years 1998--2022.  The physical (e.g.\ distance, mass, radius, temperature, etc.) and accretion properties (e.g.\ line luminosity, accretion luminosity, accretion rate) for all of the stars, brown dwarfs, and planetary mass companions were uniformly rederived in order to reduce systematic scatter in the $\dot M$--$M$ relationship. 
\citetalias{Betti2023} found that only 17\% of the 2--3 dex scatter in the $\dot M$--$M$ relationship was due to the use of different methodologies, and that there is no significant difference among accretion rate tracers used to calculate $\dot M$s for stars.

The $\dot{M}$ values we obtain cover a similar range to what we obtained in \citetalias{Betti2023}. Overall, we find a median accretion rate of $\sim 1\times10^{-11}\ M_\odot\ \mathrm{yr}^{-1}$.  At a mass of $\sim 0.033\ M_\odot$, we find the largest range of accretion rates, spanning almost three orders of magnitude from $1\times 10^{-12}$ to $6.2\times10^{-10}\ M_\odot\ \mathrm{yr}^{-1}$. We find the strongest accretion rates from CFHT-BD-Tau 4, ISO-Oph 032, and ISO-Oph 102, which are at the border of the hydrogen burning limit and are considered very low mass stars/BDs. We additionally overlay the CASPAR $\dot M \propto M_*^{2.02}$ relationship from \citetalias{Betti2023} as solid black line, and find visually that our sample lies nicely along this relationship. 


\subsection{Accretion Scatter in the BD Regime}\label{sec:scatter}

In \citetalias{Betti2023}, we hypothesize that the scatter in the substellar regime is influenced by the use of stellar scaling relationships to calculate accretion rates.  We show that substellar accretion rates derived from NIR emission lines with stellar scaling relationships have a larger dispersion off of the $\dot M \propto M_*^{2.02}$ relationship at a given mass compared to accretion rates measured by continuum excess and NIR derived accretion rates for higher mass objects.  Below, we calculate the scatter between NIR- and continuum-excess derived accretion rates using our new BD-only scaling relationships. 

Since the majority of our TripleSpec sample has ages $< 2.6$~Myr or $>10$~Myr (see Fig.~\ref{fig:soar_phyparams}), we use a similar age sample in CASPAR to account for a potential age dependence on accretion rate when comparing samples for the analysis below.  We first find all of the $<2.6$~Myr and $>10$~Myr BDs in CASPAR (this includes all of the objects in our sample) with accretion rates measured with excess continuum ($N=60$), Pa$\beta$ ($N=65$), or Pa$\gamma$ ($N=19$) emission lines. 

\begin{figure*}[hptb]
    \centering
    \includegraphics[width=\linewidth]{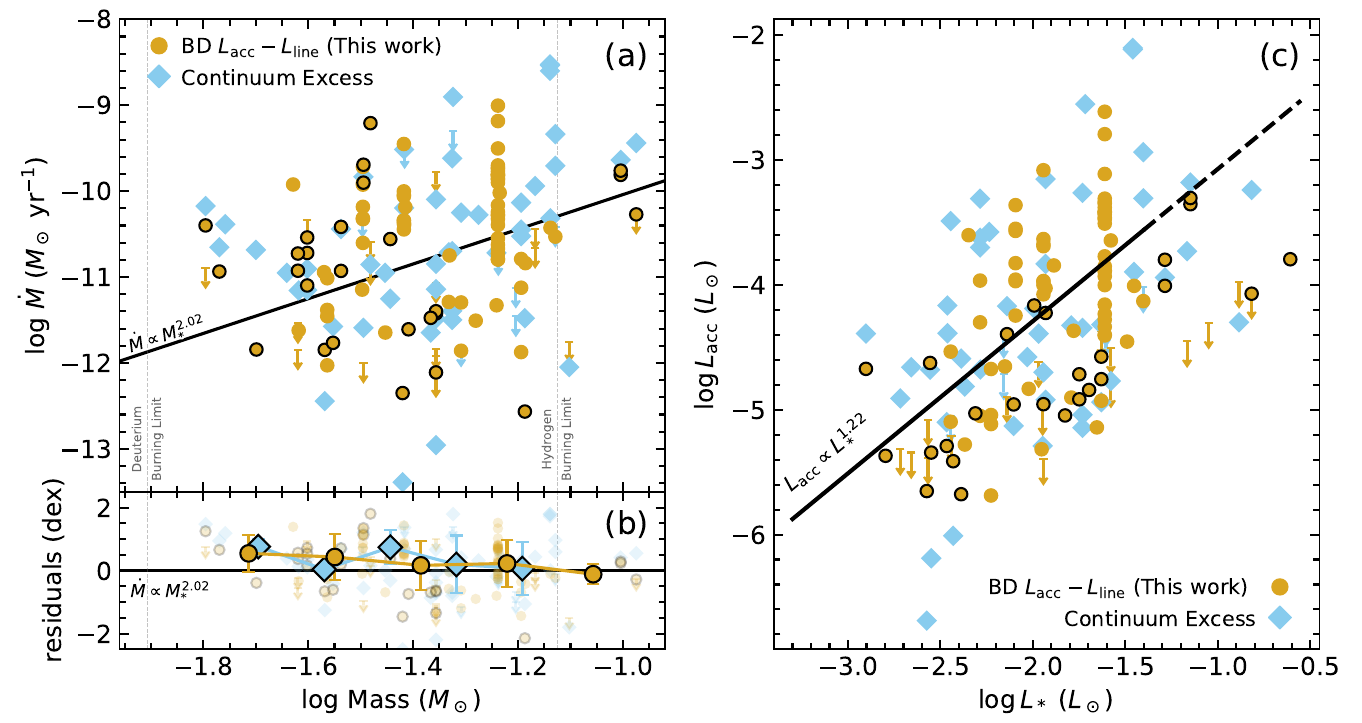}
    \caption{\textbf{a)} Accretion rates calculated for our sample of BDs and the $<$2.6~Myr and $>$10~Myr objects from CASPAR \citepalias{Betti2023}. The objects with UV continuum excess have their accretion rates shown as blue diamonds, including the objects from this work. The objects with NIR line emission have accretion rates measured using our new BD relationships and are shown as as gold circles. Our sample is shown with black edges.
    The black line is the total population fit found from CASPAR \citealt{Betti2023}.
    \textbf{b)} Residuals between the total population fit and the two samples. Overlain are the binned residuals for each sample space every $\log M = 0.15\ M_\odot$. 
    We find that substellar accretion rates appear to follow the nominal $\dot M\propto M_*^{2.02}$ relationship when properly applying BD-derived scaling relationships.  
    \textbf{c)} Accretion luminosity calculated for our sample of BDs and the $<$2.6~Myr and $>$10~Myr objects from CASPAR \citepalias{Betti2023}. Colors are as in panel a. The best fit is overlain as a black line with the extrapolation of the fit beyond the range of the fit shown as a dashed line.}
    \label{fig:soar_alcalasoarexcess}
\end{figure*}

We then re-derive the accretion rates from emission lines using our new BD scaling relationships (Equations~\ref{eqn1} and~\ref{eqn2})
In Figure~\ref{fig:soar_alcalasoarexcess}a, we show the continuum excess-derived brown dwarf accretion rates as blue diamonds, and the Pa$\beta$- and Pa$\gamma$-derived accretion rates as gold circles, respectively. Our sample is highlighted with black edges. In Figure~\ref{fig:soar_alcalasoarexcess}a, we overlay the total population $\dot M\propto M^{2.02}_*$ CASPAR relationship as a black line.

We see the gold accretion rates derived with the new BD scaling relationships are consistent with the excess continuum, and exhibit similar scatter around the canonical relation. This is evident in Fig.~\ref{fig:soar_alcalasoarexcess}b,
where we calculate the residuals of the continuum excess and combined CASPAR$+$SOAR samples compared to the $\dot M\propto M^{2.02}_*$ relationship.
We bin the residuals as a function of mass across the BD mass regime, shown as larger connected markers. We find consistent average accretion rates between our new line scaling relations and the continuum excess rates as a function of mass. If we consider the scatter in continuum excess as the ``real'' accretion scatter (as the rates are derived directly), both samples produce binned residuals that are small and consistent within 1$\sigma$, with the average residual $\sigma_{{\dot M}} = 0.36\pm0.30$~dex from continuum excess and $0.25\pm0.22$~dex from line scaling relationships. Using our new scaling relationship decreases the scatter by 0.55~dex relative to the analysis in \citetalias{Betti2023}, which used the NIR scaling laws of \citet{Alcala2017} and exhibited a scatter of 0.8~dex \citepalias[see Fig.~9b of][]{Betti2023}. This suggests that application of stellar scaling relations artificially inflates accretion rate variance in the substellar regime.


\subsection{Accretion Luminosity -- Luminosity Correlation in the BD Regime}
We briefly comment on the $L_\mathrm{acc}-L_*$ correlation found using now consistent excess continuum and line emission derived accretion luminosities.  Previous work has found that $L_\mathrm{acc}$ is strongly correlated with $L_*$, bound by $L_\mathrm{acc}=L_*$ at high $L_\mathrm{acc}$ \citep{Clarke2006}. T-Tauri objects in the $-2 < \log L_*/L_\odot<0$ range have been found to follow a steeper $L_\mathrm{acc}$--$L_*$ correlation compared to Herbig Ae/Be stars \citep[e.g.][]{Alcala2014, Mendigutia2015, Alcala2017} as a result of differences in photospheric properties, such as the stellar temperature and the fraction of the photosphere covered by the accretion shock \citep{Mendigutia2015}.

With significantly more substellar objects at $\log L_*<-1.2$ compared to previous studies, we extend this correlation into the substellar regime, as shown in Fig.~\ref{fig:soar_alcalasoarexcess}c. 
We fit $L_\mathrm{acc}$ as a function of $L_*$ for $-3<\log L_*/L_\odot<-1.2$ to measure the correlation. We do not fit the points with $\log L_*>-1~L_\odot$, as the luminosities are highly incomplete.   We find a best-fit slope of $s=1.22\pm 0.17$. This is consistent with the slopes found by \citet{Alcala2014} ($s=1.26\pm0.14$) for more luminous objects ($-2.2<\log L_*/L_\odot<0.4$).

Unlike at the Herbig/T-Tauri boundary, where the slope decreases with increasing luminosity, we find a consistent slope between T-Tauri stars found by \citet{Alcala2014} and our BDs. If the Balmer excess produces the majority of the accretion excess, as we have assumed, this could indicate stars and BDs are producing proportionally similar accretion flows.  We discuss this further in Section~\ref{sec:lineratio-lineratio}.


\section{Accretion Mechanisms in the Substellar Regime}\label{sec:lineratios}

Magnetospheric accretion flow models, wherein material travels along relatively narrow columns, have been often applied to help explain the emission seen in stars \citep{Gatti2006, Kwan2011, Thanathibodee2019}. In these models, the hydrogen line emission primarily comes from the accretion flow, while the majority of the accretion luminosity is converted into excess continuum emission. 

However, for planets, theoretical modeling has shown that the fraction of energy from line emission is significantly larger compared to T Tauri stars \citep{Aoyama2021, Hashimoto2025}.  For BDs, due to the smaller mass, lower mass loss, and lower magnetic field strengths \citep{Aoyama2021} associated with low mass objects, material falls onto BDs at lower free fall velocities.  This can produce a smaller shock that does not fully ionize hydrogen, potentially producing hydrogen line emission at the shock as well as excess continuum emission. \citet{Aoyama2021} found that the $L_\mathrm{acc}$--$L_\mathrm{line}$ relationships
obtained from post-shock emission model require higher values for $L_\mathrm{acc}$ compared to the stellar accretion-flow mechanism for the same $L_\mathrm{line}$ due to these differences in emission. 

BDs have been assumed to be at the tail end of the stellar initial mass function and therefore to form and accrete similarly to stars \citep{Muzerolle2005}. In order to quantify and test this assumption, we can try to distinguish between these two accretion models using line ratios.


\subsection{Application of Prior Methodologies to Distinguish Line Origin}

Observed accretion line ratios, particularly Pa$\beta$/Br$\gamma$, have previously been interpreted via comparison to the predictions of models of ``Case~B'' radiative ionization and recombination \citep{Baker1938,Hummer1987,Storey1995} to try to determine the origin of line emission in T Tauri stars.

\citet{Gatti2006} argued that Pa$\beta$/Br$\gamma < 3.5$ do not follow Case~B and instead must form from cold, optically thick gas located at accretion shocks on the stellar photosphere; when $\dot M$ is low enough, the hot spots become optically thin to the emission lines.  
On the other hand, for high $\dot M$, higher ratios, Pa$\beta$/Br$\gamma \sim 6$, were found to follow Case~B predictions for optically thin lines emitting from an accretion flow via magnetospheric accretion.   

\citet{Gatti2006} found that for BDs with low accretion rates and low Pa$\beta$/Br$\gamma$ ratios (i.e. optically thick emission), the optically thin continuum allows for line emission to form in the shock-heated photosphere.   \citet{Aoyama2020} additionally presents a detailed discussion of the assumptions of Case~B from \citet{Hummer1987} and \citet{Storey1995} in relation to planetary shocks, and state that they cannot apply to the accretion shock at planetary-mass objects \citep[see Appendix~B of][for their arguments]{Aoyama2020}.

While Pa$\beta$/Br$\gamma$ ratios are predicted to be lower in an optically thick case, other physical effects are also at play. In particular, in lower mass objects like BDs, the accretion flow is slower and the characteristic length scale is smaller than for stars.  At a fixed accretion rate, therefore, the smaller geometry increases density, as does the slower infall ($\dot M = \rho \times v \times \mathrm{area}$). Therefore, an optically thicker accretion flow in BDs compared to TTS is qualitatively plausible where their accretion rates overlap. So while a low Pa$\beta$/Br$\gamma$ is inconsistent with both flow and shock models at typical optical depths in T Tauri stars, a low \PaB/\BrG ratio cannot exclude either emission mechanism for lower mass objects. More modeling work beyond the scope of this paper will be necessary to test these competing effects.  

In other previous work, \citet{Antoniucci2011} found that BDs spanned the line ratio threshold of Pa$\beta$/Br$\gamma=3.5$ with no correlation with mass accretion rate, as seen by \citet{Gatti2006}. They additionally found that modeling the line emitting region sizes produced accretion spots that would be larger than a typical stellar disk, indicating accretion spot could not be the origin of the lines. They argued that the high optical depths responsible for low ratios could instead be a result of outflows or geometric effects. As we only detect Br$\gamma$ in two BDs, we calculate primarily Pa$\beta$/Br$\gamma$ lower limits.  We find that only 3/15 objects with Pa$\beta$ detections lie below Pa$\beta$/Br$\gamma = 3.5$, and the ratios also show no correlation with accretion rate. 


\subsection{Comparison to Accretion Shock Models} \label{sec:vff}

\begin{figure}[!tp]
    \centering
    \includegraphics[width=1.1\linewidth]{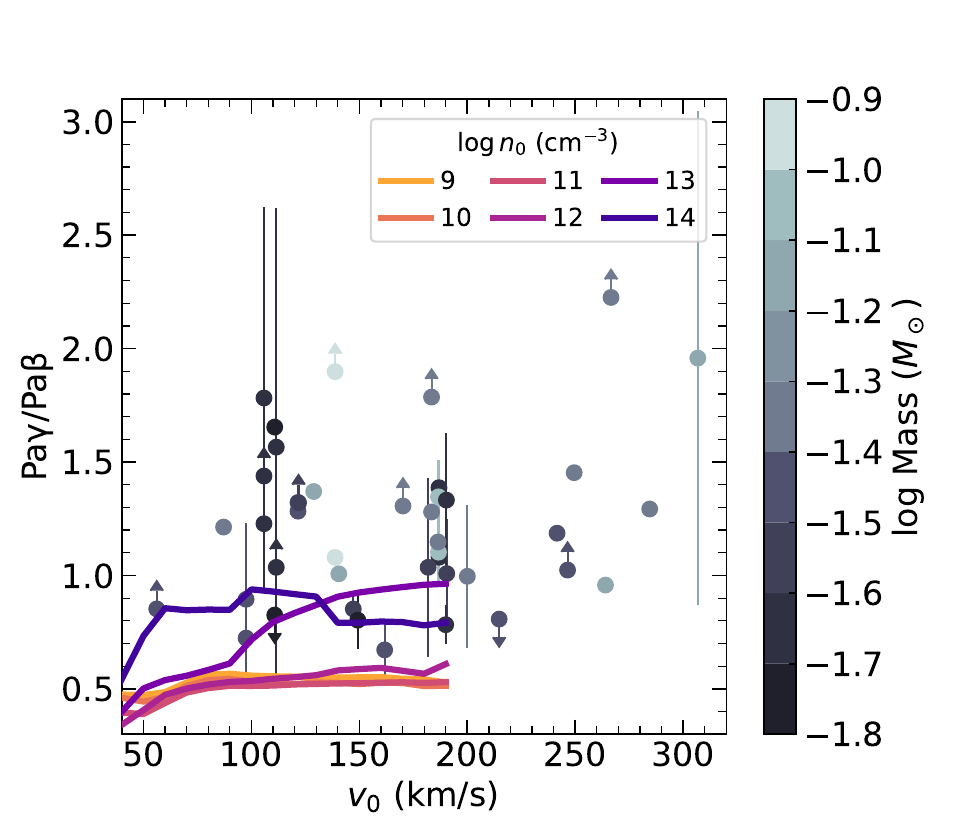}
    \caption{Pa$\gamma$/Pa$\beta$ line ratio as a function of preshock velocity for our sample compared to predictions from \citet{Aoyama2021} for planetary shock accretion, shown as solid lines corresponding to number density.  We find our sample either has preshock velocities $> 200$~km/s or $n_0>10^{13}\ \mathrm{cm}^{-3}$. The latter indicates that the line emission is likely not coming from a spherical shock geometry.}
    \label{fig:soar_preshock}
\end{figure}

We now compare the measured Pa$\gamma$/Pa$\beta$ line ratios to theoretical predictions within an accretion shock paradigm \citep{Aoyama2021}. We consider different preshock densities\footnote{It has the units of a number density but $n_0=X\rho_0/m_\mathrm{H}$ is directly proportional to the mass density $\rho_0$, with $X=0.75$ the hydrogen mass fraction and $m_\mathrm{H}$ the mass of the hydrogen atom}. $n_0$ and preshock velocities $v_0$, assumed to equal the free-fall velocity $v_\mathrm{ff}$, given by 
\begin{equation} \label{eqn:vff}
    v_\mathrm{ff} = \sqrt{\frac{2GM_*}{R_*}\left(1-\frac{R_*}{R_M}\right)}, 
\end{equation}
where $M_*$ and $R_*$ are the mass and radius of the accretor, respectively, and $R_M$ is the magnetospheric radius. $R_M$ is assumed to be the truncation radius at $5R_*$.  In Fig.~\ref{fig:soar_preshock}, we find $v_\mathrm{ff}\sim50-300$~km/s (average $\sim164\pm60$~km/s) for our objects, with the majority (24/32) of our objects lying above the line ratio predictions for $n > 10^{14}\ \mathrm{cm}^{-3}$. 

From the shock models, BDs are predicted to have low enough free fall velocities ($v_\mathrm{ff}\lesssim175$~km/s; \citealp{Aoyama2026}) for the gas not to be fully ionized in the line-emitting postshock region, enabling H\,\textsc{i} line emission. However, as shown in Fig.~\ref{fig:soar_preshock}, we find about  half (17/32) of our objects have free fall velocities ($> 175$~km/s) high enough 
such that shock heating of the gas is strong enough for hydrogen to be fully ionized, and emission from accretion funnels (pre-shock) to dominate.  As a test, we decrease the truncation radius in Equation~\ref{eqn:vff}, as recent observations of substellar objects find that the truncation radius can be smaller, down to $\sim2.5\ R_\mathrm{*}$ \citep{Thanathibodee2023, Armeni2024, Venuti2026, Aoyama2026}; however, this only moves our objects slightly to the left by $\sim5$ km/s in Fig.~\ref{fig:soar_preshock}, not significantly affecting our results. 

Towards low masses or small truncation radii, the free-fall velocity at the surface of a BD is sufficiently low ($v_\mathrm{ff}\lesssim175$~km/s; \citealp{Aoyama2026}) for the gas not to be fully ionized in the line-emitting postshock region, enabling H~\textsc{i} line emission. However, from Fig.~\ref{fig:soar_preshock}, we find that this could occur for about half of our objects only if we extrapolate to very high preshock densities.   

Fig.~\ref{fig:soar_preshock} shows that our sample of BDs have a wide range in free fall velocity that spans across this $> 175$~km/s border, likely indicating we are seeing some BDs with accretion flow dominated emission and some with postshock dominated emission. \citet{Aoyama2026} cautions that this is likely not a sharp change, but gradual, with other mechanisms of accretion remaining non-negligible contributors to the line emission.
 

\subsection{Comparison between Accretion Flow and Accretion Shock Models} \label{sec:lineratio-lineratio}

Finally, we compare the Pa$\gamma$/Pa$\beta$ and Pa$\gamma$/Br$\gamma$ line ratios of the shock models \citep{Aoyama2021} and accretion flow models \citep{Kwan2011} to our derived line ratios. This method has been used to help distinguish between dominating accretion geometries for planetary objects \citep{Betti2022b,Betti2022c, Aoyama2024, Hashimoto2025}, and relies on some line ratio correlations differing for shock versus accretion-flow emission. For our models of the accretion flow, we use the local line excitation slab models from \citet{Kwan2011}, and treat each slab with a constant temperature and preshock number density. These models take into account optically thick emission lines and span a range of gas densities and temperatures compared to Case~B models. For full details on the models, and differences between accretion flow versus shock, see \citet{Kwan2011}, \citet{Aoyama2018} and \citet{Hashimoto2025}.

\begin{figure}[htp]
    \centering
    \includegraphics[width=\linewidth]{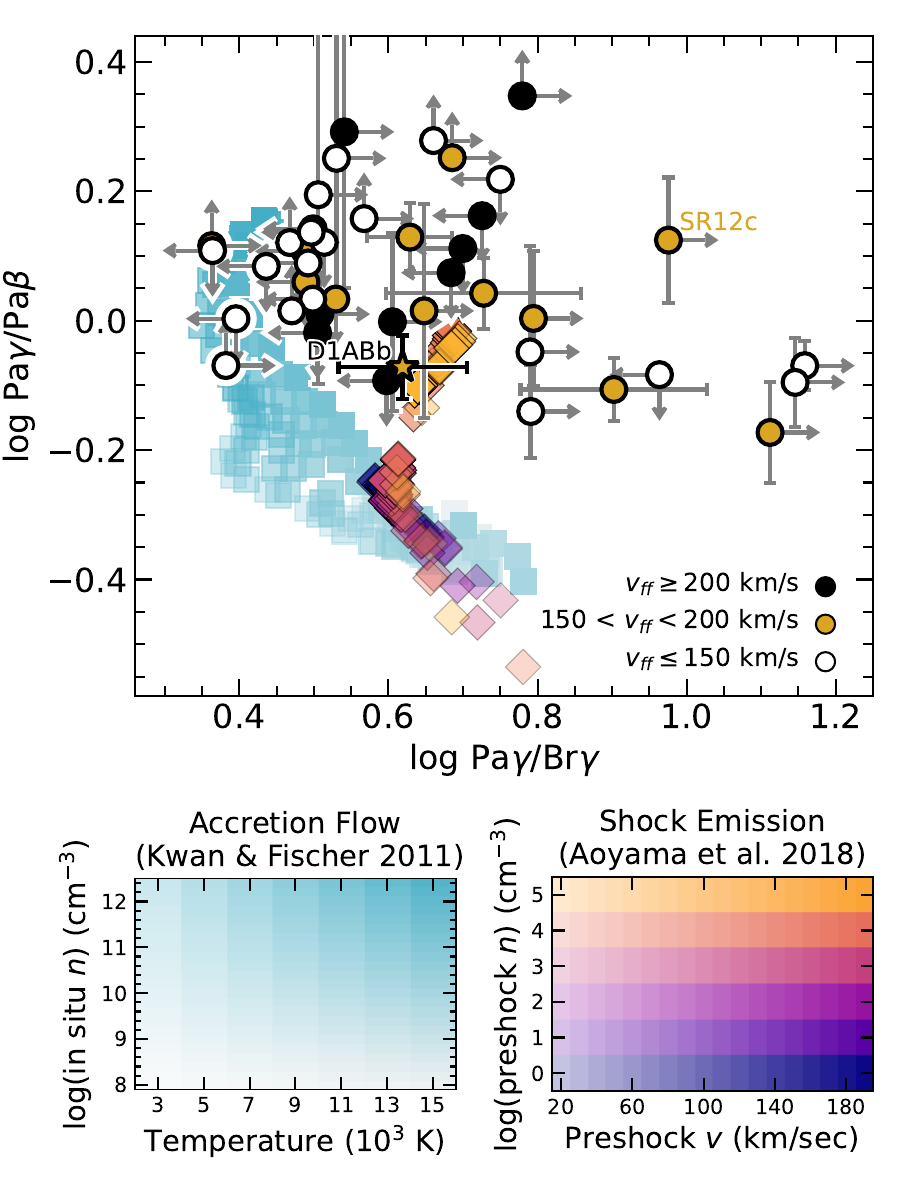}
    \caption{Predicted line ratios for accretion flow models \citep[][blue squares]{Kwan2011}, and accretion shock emission \citep[][purple to yellow diamonds]{Aoyama2018} models.  Our sample is shown as circles, with objects with $v_{\rm ff}>200$~km/s shown with a black marker, objects with $v_{\rm ff}$ between 150 and~200~km/s shown in gold, and objects with $v_{\rm ff}<150$~km/s in white. We overlay the NIR detection of the planetary mass companion Delorme 1 ABb \citep[D1ABb, gold star;][]{Betti2022b} measured with TripleSpec4.1 as a comparison to SR12 c (gold circle).}
    \label{fig:lineratio}
\end{figure}

We show the line ratios in Fig.~\ref{fig:lineratio}. However, with only two Br$\gamma$ detections, most of our line ratios are considered lower limits. To classify the objects, we follow the approach of \citet{Hashimoto2025} and separate them into four categories (accretion flow model, shock model, either/both, neither) based on overlap between model and the data's 1$\sigma$ error bar. For upper limits, we assign a 10\% error. We find 20 line ratios are categorized as accretion flow-dominated emission, six as shock-dominated emission (2MASS J11020983-3430355, 2MASS J12073346-3932539, 2MASS J16072382-2211018, DENIS-P J160603.9-205644,  ISO-Oph 032, ISO-Oph 102), one as both (KPNO Tau 12), and 15 as neither.  We do not find a dependence with mass or spectral type for which type of accretion dominates the emission. 

Below, we comment on the position of different objects in the \PaG/\PaB--\PaG/\BrG diagram (Fig.~\ref{fig:lineratio}). The planetary mass companion, SR12 c, lies significantly far from either model. This is in stark contrast to the bound companion, Delorme 1 (AB)b (shown as a gray star in Fig.~\ref{fig:lineratio}), for which NIR line ratios, also measured with SOAR/TripleSpec, determined that the emission is likely coming from shock-heated gas \citep{Betti2022b,Betti2022c}\footnote{\citet{Demars2026} concluded from Balmer lines that magnetospheric accretion is taking place, while \citet{Viswanath2026} find the He\,\textsc{ii} is likely emitted in the postshock region.  There seems to be emission likely coming from both mechanisms.}. 
Of the nine objects observed in multiple epochs, we find that three (Cha H$\alpha$ 1, Cha H$\alpha$ 2, Cha H$\alpha$ 7) switch in and out of being accretion flow-dominated (accretion flow model to neither and vice versa), while Iso-Oph 032 and ISO-Oph 102, which have stellar-like masses ($M=0.032\ M_\odot$ and $M=0.099\ M_\odot$, respectively), switch in and out of being shock-dominated (shock model to neither and vice versa). However, for all nine multi-epoch objects, the line ratios are within 1$\sigma$ of each other, indicating this switch is not statistically significant and may be a result of intrinsic variability. 

Using the results of Figs.~\ref{fig:soar_preshock}--\ref{fig:lineratio}, we find that the majority (36/42) of observed line ratios are broadly inconsistent with shocked emission models and appear more consistent with either accretion flow models ($N=20$) or neither model ($N=15$). However, when we separate our sample by the measured free fall velocity (into bins surrounding the turnover point at 175~km/s where dominating shocked emission gradually switches to accretion flow dominated emission; see Fig.~\ref{fig:lineratio} and Section~\ref{sec:vff}), we find no significant difference with either quantity.  This may indicate that both accretion flow and shock emission contribute substantially to line emission in substellar objects. However, as discussed in Sec.~\ref{sec:lineratios}, line emission can also contribute measurably to the total accretion luminosity in a shock emission paradigm, while the continuum excess dominates in a magnetospheric accretion flow.  If our BDs have both components, this could result in lower continuum excess emission and therefore, an underestimated accretion luminosity, if $L_\mathrm{acc}$ is only inferred from continuum excess.  

\citet{Hashimoto2025} were able to distinguish more clearly between the flow and shock-dominated objects using resolved line profiles from Subaru/HDS ($R\sim \text{36,000}$).  The $R\sim3500$ resolution of TripleSpec is not sufficient to look for characteristics of the accretion geometry using line profiles, and higher resolution observations are needed. Therefore, while the NIR line ratios can help distinguish between accretion geometries in certain cases \citepalias[see][]{Betti2023}, other line diagnostics or higher-resolution observations are necessary to confirm accretion geometry for BDs.


\section{Conclusion}\label{sec:soar_conclusion}

We investigate the BD $\dot M$--$M_*$ relationship and use NIR H~\textsc{i} line ratios and theoretical line emission models to study the nature of accretion in the BD mass regime.
We look at a sample of 32 young accreting BDs with TripleSpec 4.1 at SOAR and TripleSpec at APO over a range of masses located between the deuterium and hydrogen burning limits. We use 1--2.4~$\upmu$m spectra to model the physical characteristics of these objects in order to calculate accretion rates from the NIR hydrogen line emission. We find the following: 

\begin{itemize}
    \item Pa$\gamma$ and Pa$\beta$ emission is detected in 20 and 15 objects, respectively, while Br$\gamma$ is only detected in two.  
    \item For objects with measured UV continuum derived accretion luminosities ($N\sim24$), we calculate empirical relationships between continuum-derived accretion luminosities and our measured line luminosities for Pa$\gamma$ and Pa$\beta$. We find similar slopes compared to previous work on higher mass YSOs \citep{Alcala2014, Alcala2017, Fiorellino2025} but with a lower intercept.  
    \item We compare our sample to the best fits found in CASPAR \citepalias{Betti2023}. BD accretion rates derived using the new BD scaling relationships are in better agreement with the $\dot M\propto M_*^{2.02}$ relationship found by \citetalias{Betti2023}. Using scaling relationships derived for brown dwarfs decreases the systematically higher $\dot M$s previously measured for objects in the substellar regime, and brings them in agreement with accretion rates measured directly using continuum excess. 
    \item By calculating emission line ratios and comparing them to predictions of shock-heated accretion and accretion-flow models, we determine that line ratios for our sample do not align more closely with either model, but instead span across the parameter space.  This may indicate that neither mechanism dominates line emission for accreting brown dwarfs, and that a mixture of both shock emission and magnetospheric accretion flow emission will be required for future modeling efforts. 
\end{itemize}

These results suggest that stellar empirical scaling relationships likely can not be extended into the substellar regime and BD relationships are necessary to accurately derive accretion rates and understand BD accretion. However, we caution that if emission partly comes from accretion shocks, this can lower the emission from excess continuum and result in underestimates of the accretion luminosity. 
Detailed characterization of resolved line profiles will help distinguish the extent each accretion mechanism contributes to the line emission and the overall accretion luminosity.  


\begin{acknowledgments}
We thank the referee for a useful and detailed review that helped us improve the manuscript.
SKB acknowledges support for this work from the NASA Future Investigators in NASA Earth and Space Science and Technology grant 80NSSC22K1750 (Future Investigator (FI): S.~K.~ Betti; PI: D.~Calzetti, Co-I: K.~Follette). KBF acknowledge funding from
NSF-AST-2009816. GDM acknowledges the support of the Deutsche Forschungsgemeinschaft (DFG) through grant MA~9185/2-1.
APO TripleSpec observations were acquired through time leased by Colgate University and the Northeast Participation Group.
This research has benefited
from the SpeX Prism Spectral Libraries, maintained by Adam Burgasser at \url{http://www.browndwarfs.org/spexprism}. This work has made use of data from the European Space Agency (ESA) mission
{\it Gaia} (\url{https://www.cosmos.esa.int/gaia}), processed by the {\it Gaia}
Data Processing and Analysis Consortium (DPAC,
\url{https://www.cosmos.esa.int/web/gaia/dpac/consortium}). Funding for the DPAC
has been provided by national institutions, in particular the institutions
participating in the {\it Gaia} Multilateral Agreement.
\end{acknowledgments}

\begin{contribution}
SKB wrote the telescope proposals for SOAR and obtained the data, provided the formal analysis, and wrote the manuscript.
KBF provided guidance/mentorship on proposals, execution of observations, data reduction and analysis, and drafting of the manuscript.
KWD helped with proposal writing, data interpretation, and manuscript editing.
JB wrote the telescope proposals for APO and obtained the data, as well as provided support with data reduction. 
JL helped with data analysis and edited the manuscript.  
YA, JB, GDM, CR all helped with editing the manuscript and providing interpretation of data products.     
\end{contribution}

\facilities{SOAR(TripleSpec4.1), APO(TripleSpec)}

\software{astropy \citep{2013A&A...558A..33A,2018AJ....156..123A,2022ApJ...935..167A}, 
species \citep{Stolker2020}, SpeXTool \citep{Cushing2004}, Matplotlib \citep{Hunter2007}, Numpy \citep{harris2020array},
bdfit \citep{bdfit}}

\newpage
\appendix

\section{Best-fit Model Parameters}\label{app:allmodfits}
\begin{figure}[h]
    \centering
    \includegraphics[width=\linewidth]{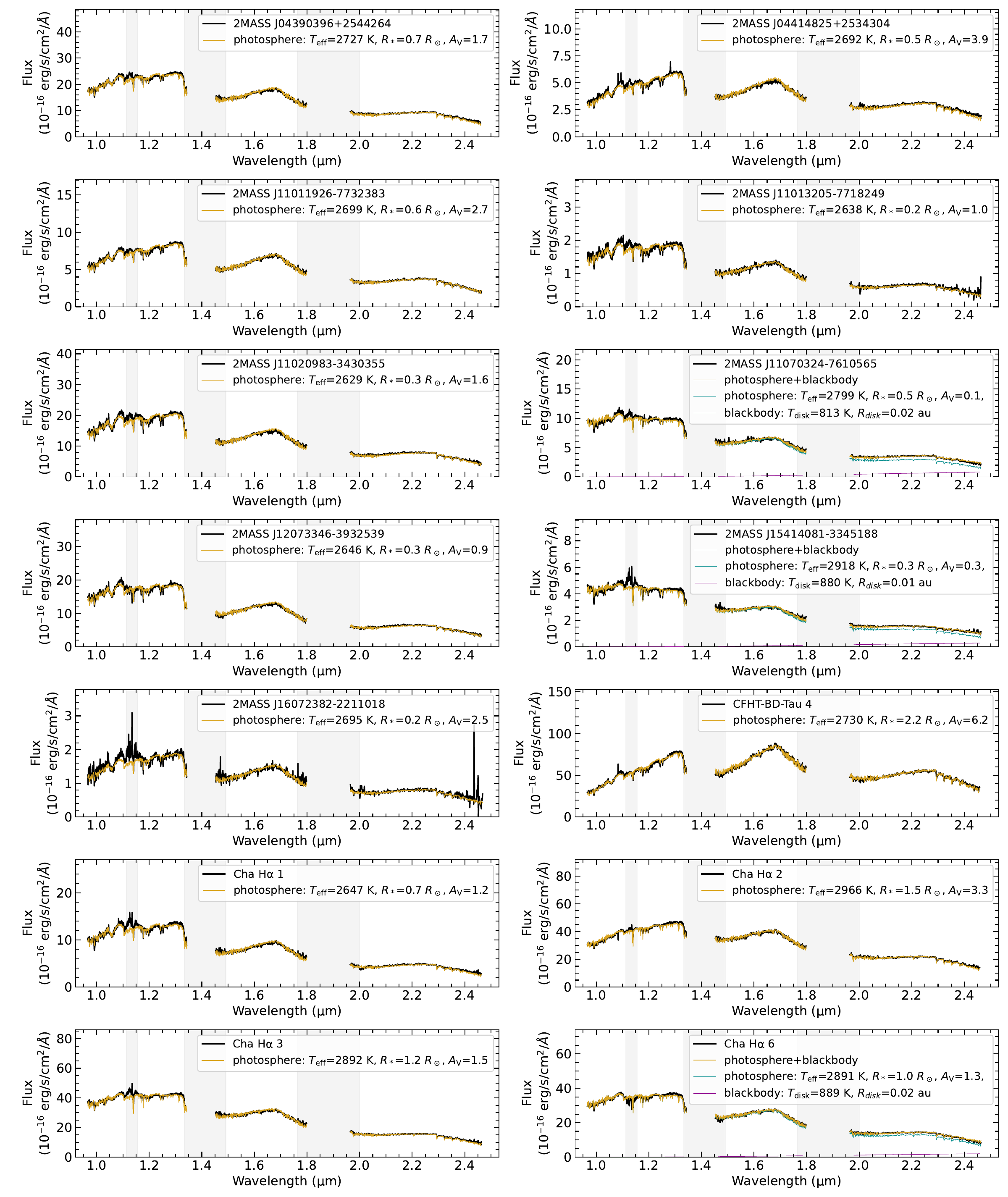}
    \caption{Spectra of objects observed with TripleSpec (black) overlaid with the best fit JHK(+disk) atmospheric \texttt{BT-SETTL-CIFIST} model (gold). The objects with a disk component also show the separate best fit components: the photospheric model is cyan,  and the blackbody disk component is magenta.  The gray bands indicate areas of high telluric absorption.}
    \label{fig:spectra1}
\end{figure}

\begin{figure}[h]
    \centering
    \includegraphics[width=\linewidth]{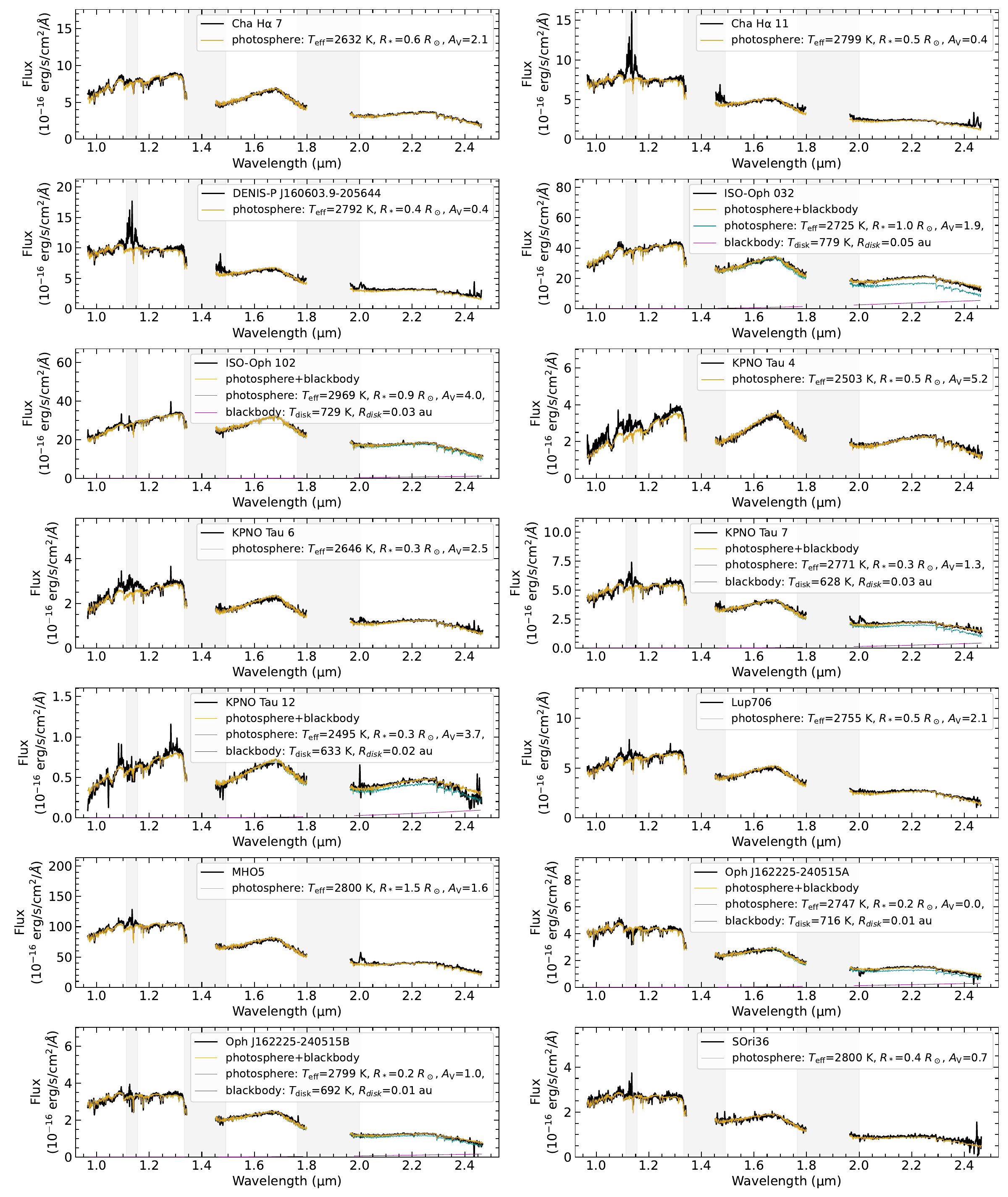}
    \caption{Same as Fig.~\ref{fig:spectra1}.}
    \label{fig:spectra2}
\end{figure}

\begin{figure}[h]
    \centering
    \includegraphics[width=\linewidth]{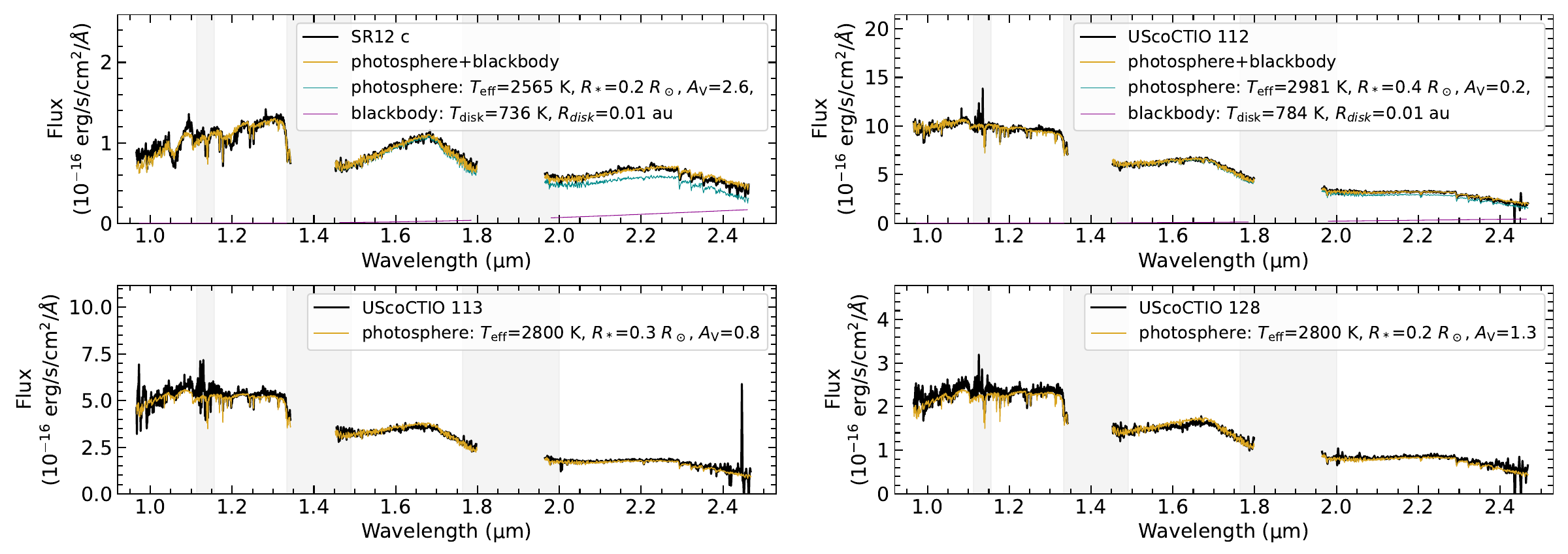}
    \caption{Same as Fig.~\ref{fig:spectra1}.}
    \label{fig:spectra3}
\end{figure}

In Figs.~\ref{fig:spectra1}-\ref{fig:spectra3}, we show the best fit JHK or JHK+disk atmospheric model given in Table~\ref{tab:phyprop} overlaid on the object spectra.  For the objects with a disk component, we plot the separate photosphere and disk components as well as the combined model.   

\section{Spectral Types}\label{app:spectraltypes}
In Table~\ref{tab:sptypes}, we provide the best spectral type template, spectral type, and visual extinction found using the SpeX Prism Spectral Libraries of field M-type brown dwarf templates along with the spectral types computed from the best fit atmospheric fitting temperatures using the spectral type to temperature conversion of \citet{Herczeg2014}.  Finally, we list the spectral type and visual extinction adopted for this work.  

\section{\texorpdfstring{Br$\gamma$}{BrG} Line Flux Measurements}\label{app:BrG_accretion}
In Table~\ref{tab:BrGsoar_accretion}, we provide the line flux and luminosity for the Br$\gamma$ emission lines for our sample.  Only two objects (ISO-Oph 102 and KPNO Tau 6) have Br$\gamma$ detections, likely due to the faintness of the line, especially given the low accretion rates of the BD sample.  

\section{Emission Lines}\label{app:spectral_lines}
\begin{figure*}[h]
    \centering
    \includegraphics[width=\linewidth]{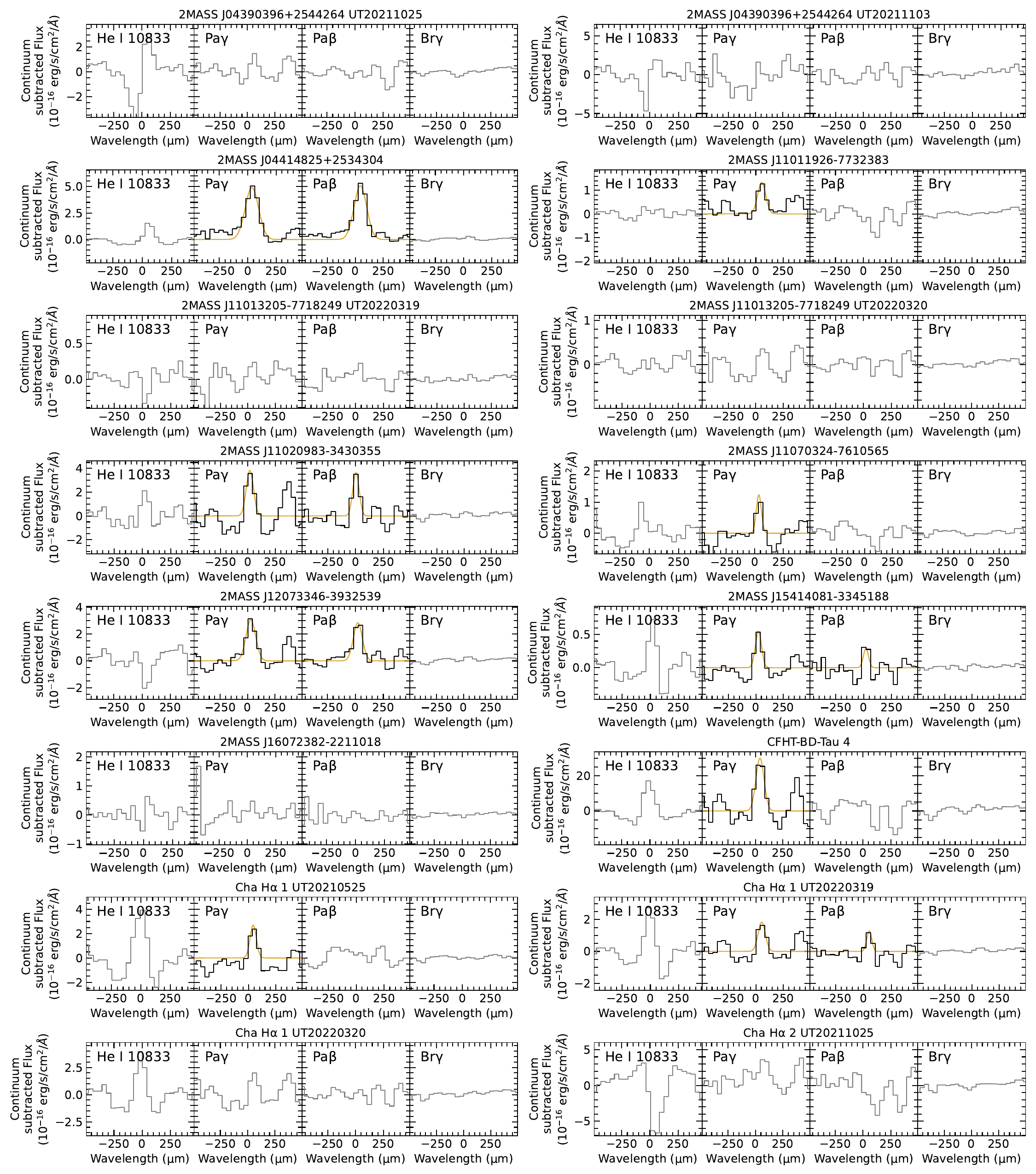}
    \caption{De-reddened and local continuum subtracted He~\textsc{i} 10830 (left), Pa$\gamma$ (center left), Pa$\beta$ (center right), and Br$\gamma$ (right) emission lines for all objects at all epochs (see titles).  Detections for H~\textsc{i} lines fitted with a Gaussian profile (gold) are shown in black. }
    \label{fig:spectralines1}
\end{figure*}

\begin{figure*}[h]
    \centering
    \includegraphics[width=\linewidth]{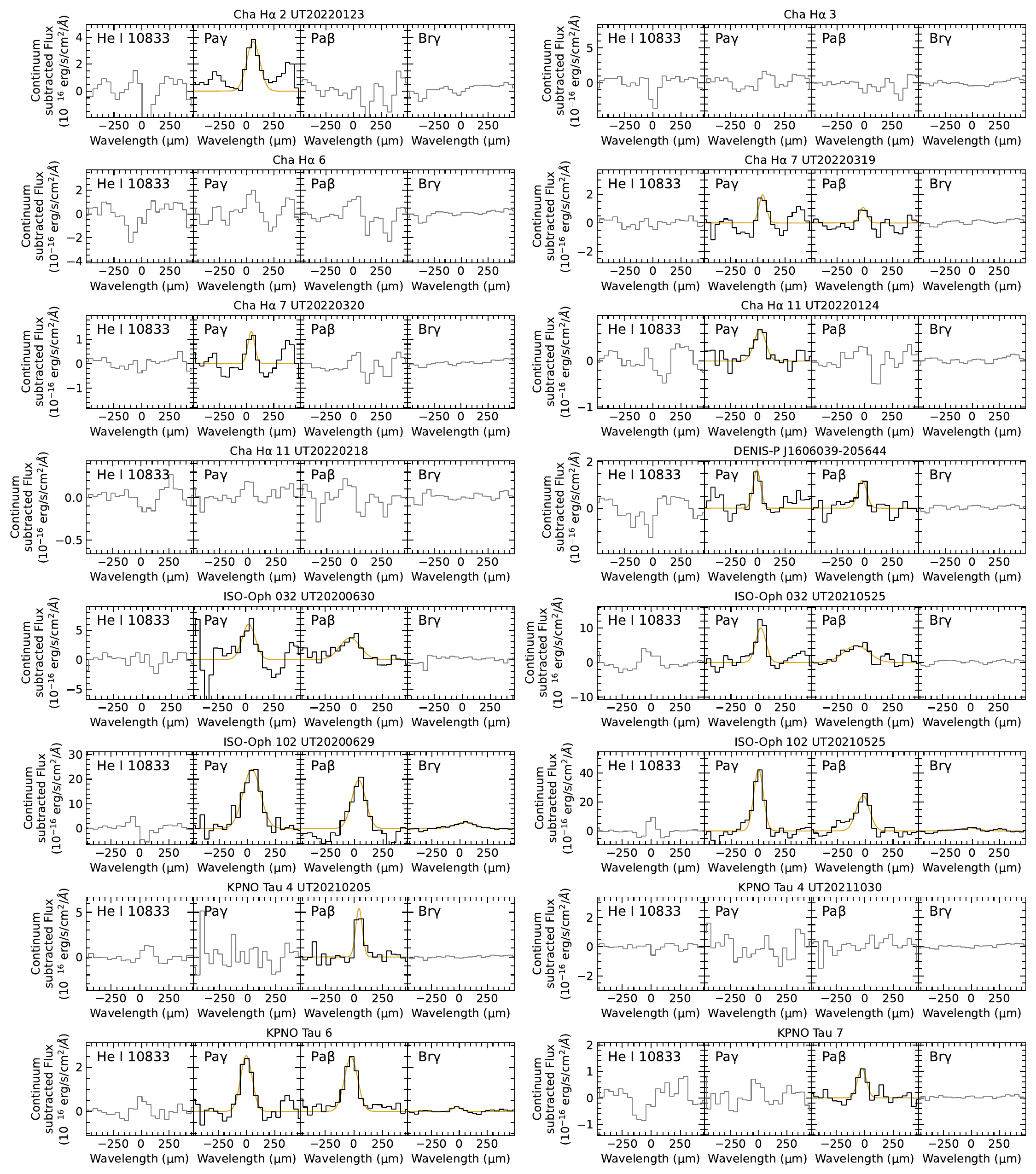}
    \caption{Same as Fig.~\ref{fig:spectralines1}.}
    \label{fig:spectralines2}
\end{figure*}

\begin{figure*}[h]
    \centering
    \includegraphics[width=\linewidth]{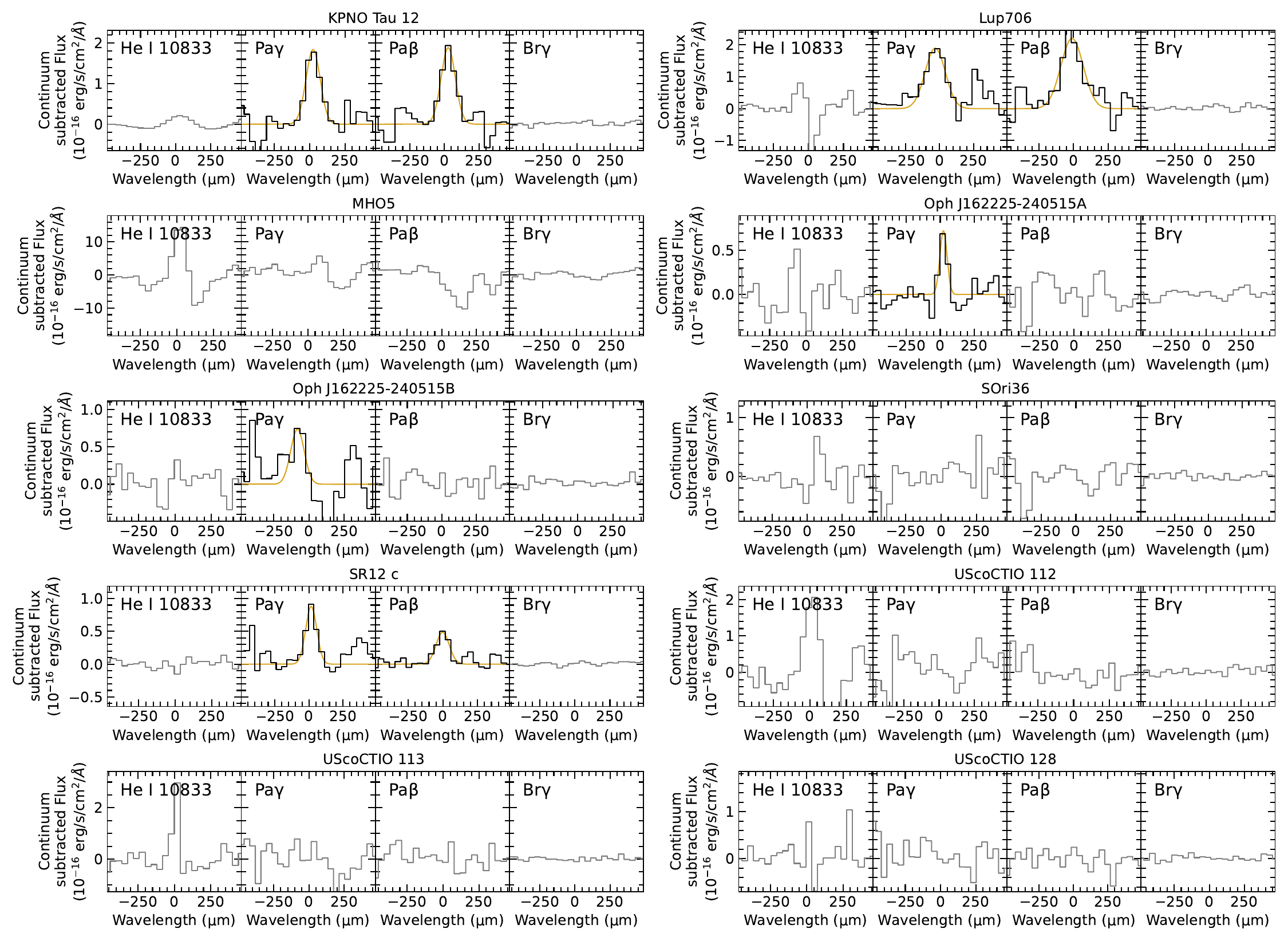}
    \caption{Same as Fig.~\ref{fig:spectralines1}.}
    \label{fig:spectralines3}
\end{figure*}

In Figs.~\ref{fig:spectralines1}--\ref{fig:spectralines3}, we show the He~\textsc{i} 1.083~$\upmu$m line, Pa$\beta$, Pa$\gamma$ and Br$\gamma$ (non-)detections for each object.  For the objects with  hydrogen line detections, we show the best fit Gaussian. Of the 32 objects observed, nine objects were observed at multiple epoch, giving 42 observed spectra.

\begin{deluxetable*}{llccccccc}
\tablecaption{Best-fit Spectral Types
\label{tab:sptypes}}
\tablewidth{0pt}
\tabletypesize{\scriptsize}
\tablehead{\colhead{name}  & \colhead{Spex Template} & \colhead{Spex $A_\mathrm{V}$} & \colhead{Spex} & \colhead{JH} & \colhead{JHK} & \colhead{JHK+disk} & \colhead{Adopted} & \colhead{Adopted $A_\mathrm{V}$}  }
\startdata
2MASS J04390396+2544264 & KPNO 2 & 1.5 & M7 & M7.25 & M7.5 &  & M7.5 & 1.7 \\
2MASS J04414825+2534304 & CFHT 3 & 3.2 & M7 & M7.5 & M7.5 &  & M7.5 & 3.9 \\
2MASS J11011926-7732383 & MHO 4 & 2.7 & M7 & M7.5 & M7.5 &  & M7.5 & 2.7 \\
2MASS J11013205-7718249 & CFHT 3 & 0.5 & M7 & M8.0 & M8.0 &  & M8.0 & 1.0 \\
2MASS J11020983-3430355 & CFHT 3 & 1.0 & M7 & M8.0 & M8.0 &  & M8.0 & 1.6 \\
2MASS J11070324-7610565 & ITG 2 & 0.2 & M7 & M7.0 & M7.0 & M7.0 & M7.0 & 0.1 \\
2MASS J12073346-3932539 & LSR 1826+3014 & 1.0 & M8 & M7.75 & M7.75 &  & M7.75 & 0.9 \\
2MASS J15414081-3345188 & 2MASS J11304030+1206306 & 0.1 & M6 & M6.25 & M6.25 & M6.25 & M6.25 & 0.3 \\
2MASS J16072382-2211018 & MHO 4 & 2.3 & M7 & M7.5 & M7.5 &  & M7.5 & 2.5 \\
CFHT-BD-Tau 4 & MHO 4 & 6.3 & M7 & M7.5 & M7.5 &  & M7.5 & 6.2 \\
Cha H$\alpha$ 1 & CFHT 3 & 0.1 & M7 & M7.75 & M7.75 &  & M7.75 & 1.2 \\
Cha H$\alpha$ 2 & 2MASS J11304030+1206306 & 2.9 & M6 & M6.0 & M6.0 &  & M6.0 & 3.3 \\
Cha H$\alpha$ 3 & ITG 2 & 1.3 & M7 & M6.25 & M6.5 &  & M6.5 & 1.5 \\
Cha H$\alpha$ 6 & SO 0253+1625 & 1.6 & M7 & M6.5 & M7.0 & M6.5 & M6.5 & 1.3 \\
Cha H$\alpha$ 7 & 2MASS J11395113-3159214 & 0.2 & M9 & M7.75 & M8.0 &  & M8.0 & 2.1 \\
Cha H$\alpha$ 11 & KPNO 2 & 0.1 & M7 & M7.0 & M7.0 &  & M7.0 & 0.4 \\
DENIS-P J160603.9-205644 & SO 0253+1625 & 0.4 & M7 & M7.0 & M7.0 &  & M7.0 & 0.4 \\
ISO-Oph 032 & 2MASS J04414825+2534304 & 1.8 & M7 & M7.25 & M8.0 & M7.5 & M7.5 & 1.9 \\
ISO-Oph 102 & 2MASS J18355309-3217129 & 4.6 & M6 & M6.25 & M6.25 & M6.0 & M6.0 & 4.0 \\
KPNO Tau 4 & KPNO 4 & 3.6 & M9 & M8.5 & M8.75 &  & M8.75 & 5.2 \\
KPNO Tau 6 & CFHT 3 & 1.6 & M7 & M7.5 & M7.75 &  & M7.75 & 2.5 \\
KPNO Tau 7 & KPNO 2 & 1.2 & M7 & M7.5 & M7.75 & M7.25 & M7.25 & 1.3 \\
KPNO Tau 12 & KPNO 4 & 2.9 & M9 & M8.0 & M7.75 & M8.0 & M8.0 & 3.7 \\
Lup706 & KPNO 2 & 1.8 & M7 & M7.25 & M7.25 &  & M7.25 & 2.1 \\
MHO5 & ITG 2 & 1.3 & M7 & M6.5 & M7.0 &  & M7.0 & 1.6 \\
Oph J162225-240515A & SO 0253+1625 & 0.3 & M7 & M7.25 & M7.25 & M7.25 & M7.25 & 0.0 \\
Oph J162225-240515B & SO 0253+1625 & 1.2 & M7 & M7.0 & M7.0 & M7.0 & M7.0 & 1.0 \\
SOri36 & ITG 2 & 0.4 & M7 & M6.75 & M7.0 &  & M7.0 & 0.7 \\
SR12 c & 2MASS J11395113-3159214 & 1.2 & M9 & M8.25 & M8.25 & M8.25 & M8.25 & 2.6 \\
UScoCTIO 112 & VB 8 & 0.0 & M7 & M6.0 & M6.75 & M5.75 & M5.75 & 0.2 \\
UScoCTIO 113 & VB 8 & 0.0 & M7 & M6.5 & M7.0 &  & M7.0 & 0.8 \\
UScoCTIO 128 & ITG 2 & 0.6 & M7 & M6.75 & M7.0 &  & M7.0 & 1.3 \\
\enddata
\end{deluxetable*}

\begin{deluxetable*}{lccc}
\tablecaption{Br$\gamma$ Flux and Line Luminosity
\label{tab:BrGsoar_accretion}}
\tablewidth{0pt}
\tablehead{\colhead{Name} & \colhead{Epoch} & \colhead{$F_\mathrm{Br\gamma}$} & \colhead{$\log L_\mathrm{line, Br\gamma}$} \\
\colhead{} & \colhead{} & \colhead{($10^{-19}$ W/m$^2$)} & \colhead{($L_\odot$)}}
\startdata														
2MASS J04390396+2544264 & 2021-10-25 & $<$2.72   & $<-$6.77   \\
2MASS J04390396+2544264 & 2021-11-03 & $<$6.66   & $<-$6.38   \\
2MASS J04414825+2534304 &  & $<$1.84   & $<-$6.97   \\
2MASS J11011926-7732383 &  & $<$1.53   & $<-$6.78   \\
2MASS J11013205-7718249 & 2022-03-19 & $<$0.40   & $<-$7.39   \\
2MASS J11013205-7718249 & 2022-03-20 & $<$0.93   & $<-$7.02   \\
2MASS J11020983-3430355 &  & $<$2.61   & $<-$7.54   \\
2MASS J11070324-7610565 &  & $<$1.11   & $<-$6.85   \\
2MASS J12073346-3932539 &  & $<$1.99   & $<-$7.59   \\
2MASS J15414081-3345188 &  & $<$0.40   & $<-$7.54   \\
2MASS J16072382-2211018 &  & $<$0.71   & $<-$7.46   \\
CFHT-BD-Tau 4 &  & $<$27.60   & $<-$5.77   \\
Cha H$\alpha$ 1 & 2021-05-25 & $<$1.92   & $<-$6.64   \\
Cha H$\alpha$ 1 & 2022-03-19 & $<$1.64   & $<-$6.71   \\
Cha H$\alpha$ 1 & 2022-03-20 & $<$3.38   & $<-$6.40   \\
Cha H$\alpha$ 2 & 2021-10-25 & $<$6.03   & $<-$6.16   \\
Cha H$\alpha$ 2 & 2022-01-23 & $<$4.48   & $<-$6.29   \\
Cha H$\alpha$ 3 &  & $<$4.05   & $<-$6.32   \\
Cha H$\alpha$ 6 &  & $<$3.44   & $<-$6.42   \\
Cha H$\alpha$ 7 & 2022-03-19 & $<$1.90   & $<-$6.68   \\
Cha H$\alpha$ 7 & 2022-03-20 & $<$1.28   & $<-$6.85   \\
Cha H$\alpha$ 11 & 2022-01-24 & $<$0.69   & $<-$7.10   \\
Cha H$\alpha$ 11 & 2022-02-18 & $<$0.42   & $<-$7.32   \\
DENIS-P J160603.9-205644 &  & $<$1.30   & $<-$7.09   \\
ISO-Oph 032 & 2020-06-30 & $<$5.11   & $<-$6.44   \\
ISO-Oph 032 & 2021-05-25 & $<$6.96   & $<-$6.31   \\
ISO-Oph 102 & 2020-06-29 & 40.20 $\pm$ 4.55 & $-$5.60 $\pm$ 0.05 \\
ISO-Oph 102 & 2021-05-25 & 32.20 $\pm$ 9.22 & $-$5.70 $\pm$ 0.12 \\
KPNO Tau 4 & 2021-02-05 & $<$1.49   & $<-$7.08   \\
KPNO Tau 4 & 2021-10-30 & $<$1.52   & $<-$7.07   \\
KPNO Tau 6 &  & 1.49 $\pm$ 0.41 & $-$7.15 $\pm$ 0.13 \\
KPNO Tau 7 &  & $<$0.96   & $<-$7.31   \\
KPNO Tau 12 &  & $<$0.60   & $<-$7.43   \\
Lup706 &  & $<$1.00   & $<-$7.04   \\
MHO5 &  & $<$14.80   & $<-$5.99   \\
Oph J162225-240515A &  & $<$0.54   & $<-$7.54   \\
Oph J162225-240515B &  & $<$0.53   & $<-$7.53   \\
SOri36 &  & $<$0.81   & $<-$6.63   \\
SR12 c &  & $<$0.35   & $<-$7.77   \\
UScoCTIO 112 &  & $<$1.06   & $<-$7.04   \\
UScoCTIO 113 &  & $<$0.93   & $<-$7.36   \\
UScoCTIO 128 &  & $<$0.57   & $<-$7.48   \\
\enddata
\end{deluxetable*}

\clearpage

\bibliography{ref}
\bibliographystyle{aasjournalv7}

\end{document}